\documentclass[a4paper,USenglish]{lipics-v2021}

\usepackage{tikz}
\usetikzlibrary{arrows.meta,calc}
\usepackage{algorithm}
\usepackage[noend]{algpseudocode}

\newcommand{\Proot}{P_{\mathrm{root}}}
\newcommand{\Trap}{\operatorname{Trap}}
\newcommand{\Refine}{\textnormal{\textsc{Refine}}}
\newcommand{\Shoot}{\textnormal{\textsc{Shoot}}}

\definecolor{chordred}{HTML}{C8102E}
\definecolor{polyblue}{HTML}{0072B2}

\algrenewcommand\algorithmicrequire{\textbf{Input:}}
\algrenewcommand\algorithmicensure{\textbf{Output:}}

\makeatletter
\newenvironment{proofidea}[1][Proof idea]{\par
  \normalfont \topsep6\p@\@plus6\p@\relax
  \trivlist
  \item[\hskip\labelsep
        \color{lipicsGray}\sffamily\bfseries
    #1\@addpunct{.}]\ignorespaces
}{\endtrivlist}
\makeatother

\title{Simple Linear-Time Polygon Triangulation}

\author{Justin Dallant}{Technische Universität Dresden, Germany} {justin.dallant@tu-dresden.de}{https://orcid.org/0000-0001-5539-9037}{}
\author{John Iacono}{Université libre de Bruxelles, Belgium}{john.iacono@ulb.be}{https://orcid.org/0000-0001-8885-8172}{}

\authorrunning{J. Dallant and J. Iacono}
\Copyright{J. Dallant and J. Iacono}


\hideLIPIcs
\nolinenumbers

\begin{document}
\maketitle

\begin{abstract}
Chazelle's linear-time algorithm for triangulating a simple polygon is a
landmark of computational geometry, but it is notoriously complicated. We present a
simplified version which we believe could be taught in a single lecture.
\end{abstract}

\section{Introduction}

Triangulating a simple polygon, that is, cutting it into triangles by
diagonals, is one of the fundamental problems of computational
geometry. Every simple polygon can be triangulated~\cite{lennes}, and
cutting off ears one by one takes $O(n^2)$ time~\cite{meisters}. Garey,
Johnson, Preparata and Tarjan~\cite{gjpt} gave the $O(n\log n)$-time
algorithm taught today~\cite{deberg}. The bound was then improved to
$O(n\log\log n)$~\cite{tarjan-vanwyk,kkt}, and with randomization to
$O(n\log^*n)$~\cite{ctv,seidel}. Finally, Chazelle~\cite{chazelle} gave a
deterministic linear-time algorithm (a randomized one came later~\cite{agr}).

Chazelle's algorithm is long and complicated. Few researchers understand how
it works, and it is prohibitively complicated to teach: textbooks state the
result without explaining it~\cite{deberg}. This is unfortunate for one of
the pillars of our field. The paper has over 1000 citations, and linear-time
triangulation is the first step of many other linear-time algorithms on
simple polygons, for example for shortest paths and
visibility~\cite{ghlst}, ray shooting~\cite{hershberger-suri}, the medial
axis~\cite{csw}, the geodesic center~\cite{geodesic-center}, and for the preprocessing of Kirkpatrick's point-location structure~\cite{kirkpatrick}.

\subparagraph*{Our contribution.} We present a version of Chazelle's
algorithm that is easy to understand, using only two well-understood
techniques: recursions on a dyadic hierarchy of
subpolylines, and the planar separator theorem~\cite{lipton-tarjan}. Our algorithm takes Chazelle's as its starting
point, with a number of changes that make it simpler; they are listed in
Appendix~\ref{app:chazelle}.

\section{Overview}\label{sec:overview}

By a classical linear-time
reduction~\cite{fournier-montuno,chazelle-incerpi}, triangulating a simple
polygon is equivalent to computing its
\emph{trapezoidation}: the subdivision obtained by drawing, from every
vertex, the horizontal segments to the left and to the right up to the first
point where they hit the polygon. We call these segments \emph{chords}. As
in~\cite{chazelle}, we work with polylines instead of polygons.

\begin{theorem}\label{thm:main}
The trapezoidation of a simple polyline with $n$ edges can be computed in
$O(n)$ time. Consequently, a simple polygon with $n$ vertices can be
triangulated in $O(n)$ time.
\end{theorem}

\subparagraph*{A dyadic hierarchy.}
Let $\Proot$ be the input polyline, with $n=2^k$ edges. Its \emph{dyadic
subpolylines} are $\Proot$, its two halves, their halves, and so on. Every
connected portion of $\Proot$ with $t$ edges can be covered by two dyadic
subpolylines with fewer than $2t$ edges. We write $m$ for
the number of edges of the subpolyline at hand.

\subparagraph*{Rough trapezoidations.}
Fix a large constant $K$. A \emph{rough trapezoidation} of a polyline $P$
with $m$ edges consists of $P$ and $O(K)$ chords of its trapezoidation,
which cut the plane into $O(K)$ \emph{cells}. A chord of the (full)
trapezoidation of $P$ that lies inside a cell but has not been drawn is
said to be \emph{missing} from that cell. Each cell is missing at most $m/K$
of the chords of the (full) trapezoidation of $P$, and each cell is bounded
by at most five chords. With it we store a planar separator of its dual graph (Section~\ref{sec:rough}). It is described by $O(K)$ chords and cells, that is, by a
constant number of words, whatever the length of $P$.

\subparagraph*{The \Refine{} loop.}
Rough trapezoidations and the final trapezoidation are computed by the same
procedure, which we call \Refine: start with the chords at the two endpoints
and at the highest vertex of the polyline; then, while some cell is still missing too many chords, find a
\emph{weight-balanced} chord inside it, and insert that chord. A chord is
weight-balanced if it splits the cell into two cells, each of which is
missing at most three quarters of the chords that were missing from the
original cell.
\begin{description}
\item[Step 1 (bottom-up).] For every dyadic subpolyline $P$, from the
shortest to the longest, refine until every cell is missing at most $m/K$
chords. This yields a rough trapezoidation of $P$ after $O(K)$ splits. Given
the rough trapezoidations of all shorter dyadic subpolylines, it takes
$O(m^{7/8})$ time (Lemma~\ref{lem:step1}), so the total time satisfies
\[
   T(m) \;=\; 2\,T(m/2) + O(m^{7/8}),\qquad\text{and thus}\qquad T(n)=O(n).
\]
\item[Step 2 (refinement, root only).] Refine $\Proot$ until no chord is
missing. Note that \emph{Step~2 is run only once}, on $\Proot$; the dyadic subpolylines are not fully trapezoidated. Step~1, in contrast, is run on every dyadic subpolyline, but
only produces rough trapezoidations; Step~2 uses these rough
trapezoidations of the proper dyadic subpolylines to find balanced chords. There
are now many splits, but splitting a cell that is missing $w$ chords takes
only $O(w^{7/8})$ time, and most splits are applied to cells that are
missing few chords. The time $C(w)$ to refine a cell that is missing $w$
chords thus satisfies
\[
   C(w) \;\le\; O(w^{7/8}) + \sum_j C(w_j),\qquad
   w_j\le\tfrac34 w,\quad \sum_j w_j\le w,\qquad\text{and thus}\qquad C(n)=O(n),
\]
where the $w_j$ are the numbers of chords missing from the cells created by
the split (Lemma~\ref{lem:step2}).
\end{description}
To keep cells bounded by few chords, whenever a cell is bounded by six
chords we split it once more,
along a \emph{chord-balanced} chord, which leaves at most five chords on the
boundary of each new cell. Such a chord always exists, and can be found
by essentially the same procedure as a weight-balanced one.

\subparagraph*{Finding a balanced chord.}
The algorithm relies on the Splitting Lemma (Lemma~\ref{lem:splitting}):
\emph{in a cell that is missing $w$ chords, a balanced chord of either kind
can be found in $O(w^{7/8})$ time, using the rough trapezoidations of the
shorter dyadic subpolylines.} The exponent is
$\frac78=\frac18+\frac34$: we try $O(w^{1/8})$ chords, and it takes
$O(w^{3/4})$ time to compute each of them.
\begin{itemize}
\item \emph{Ray shooting} (Section~\ref{sec:shooting}). Computing a chord
means finding the first point of a polyline that is hit by a horizontal ray.
For a dyadic subpolyline with $m$ edges this takes $O(m^{3/4})$ time: the
point lies on the boundary of a cell of the rough trapezoidation, and we
recurse on the dyadic subpolylines that cover the boundaries of the
candidate cells, with about $m/K$ edges each. The separator lets us consider only
about $K^{2/3}$ candidate cells, while the polylines shrink by a factor $K$, making the recursion sublinear.
\item \emph{Shrinking the cell} (Section~\ref{sec:search}). The rough
trapezoidations of the dyadic subpolylines that cover the boundary of the
cell suggest which chords to try. If none of them is balanced, they confine
all balanced chords to a smaller cell, inside which we continue. 
\end{itemize}

\subparagraph*{Organization.} Section~\ref{sec:setting} sets up polylines,
chords, subdivisions and weights, and Section~\ref{sec:rough} defines rough
trapezoidations and their separators. Section~\ref{sec:algorithm} presents
the \Refine{} loop and proves Theorem~\ref{thm:main} assuming the Ray
Shooting Lemma and the Splitting Lemma, which are proved in
Sections~\ref{sec:shooting} and~\ref{sec:search}. The appendices contain the omitted proofs, explicit constants,
handling of degeneracies and polygons, and a comparison with Chazelle's algorithm.

\section{Setting}\label{sec:setting}

\subsection{Polylines and their dyadic subpolylines}

A \emph{polyline} $P=(p_a,p_{a+1},\dots,p_b)$ is a sequence of points in the
plane, its \emph{vertices}, joined in order by segments, its \emph{edges}.
All polylines are \emph{simple}: they do not intersect themselves. A
\emph{subpolyline} of $P$ is a connected portion of $P$; its first and last
edges may be only partially contained in it, and still count as its edges.
\emph{Shorter} means having fewer edges.

\begin{figure}[t]
\centering
\includegraphics[width=.92\textwidth]{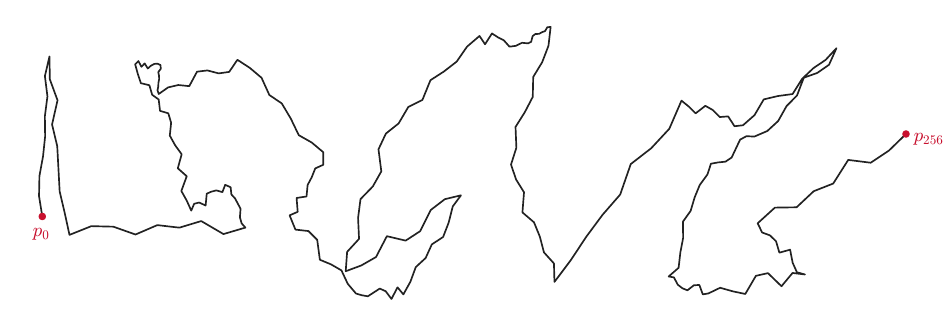}\\[4pt]
\includegraphics[width=\textwidth]{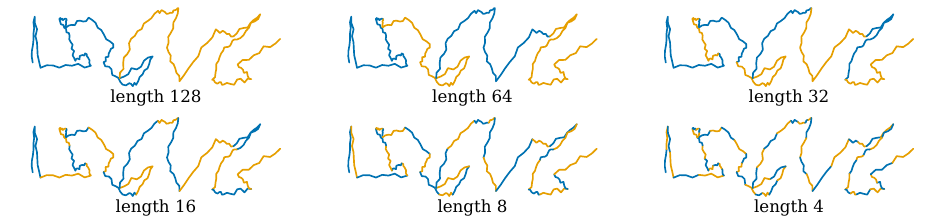}
\caption{Top: the running example $\Proot$, with $256$ edges. Below: its
dyadic subpolylines with $128,64,\dots,4$ edges, in alternating colours.
(All pictures are stretched vertically.)}
\label{fig:example}
\end{figure}

The input is the \emph{root polyline} $\Proot=(p_0,\dots,p_n)$, and we assume
that $n=2^k$. \emph{Dyadic polylines} are defined recursively:
$\Proot$ is dyadic, and if a dyadic polyline $(p_a,\dots,p_b)$ has at least
two edges, then its two \emph{halves} $(p_a,\dots,p_c)$ and
$(p_c,\dots,p_b)$, where $c=(a+b)/2$, are dyadic.
The \emph{dyadic subpolylines} of a dyadic polyline $P$ are the dyadic
polylines contained in $P$; those other than $P$ itself are called
\emph{proper}.
Figure~\ref{fig:example} shows our running example.

\begin{observation}[Covering]\label{obs:cover}
Let $P$ be a dyadic polyline with $m\ge 2$ edges, and let $\beta$ be a
subpolyline of $P$ with $t$ edges. Then $\beta$ is contained in the union of
at most two proper dyadic subpolylines of $P$, each with fewer than $2t$
edges.
\end{observation}

\subsection{Chords and the trapezoidation}

We assume that no two vertices of $\Proot$ have the same $y$-coordinate
(see Appendix~\ref{sec:wrapup}), and we fix an axis-parallel box $B$ that contains
$\Proot$ in its interior. Everything happens inside $B$.

\begin{figure}[t]
\centering
\includegraphics[width=.92\textwidth]{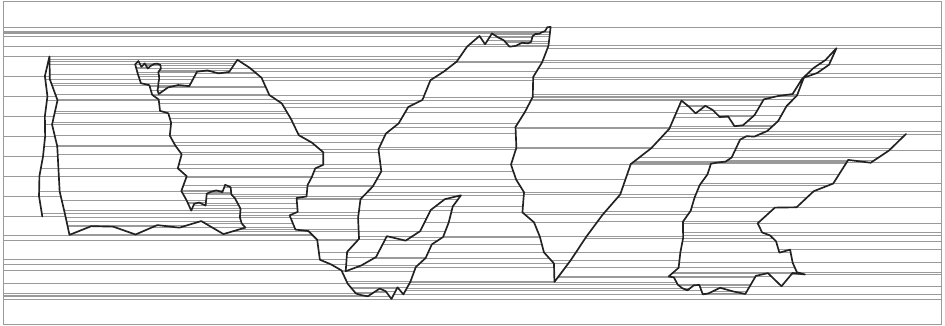}
\caption{The trapezoidation of the running example inside the box $B$: the
polyline and its $514$ anchored chords, two at each of the $257$ vertices.}
\label{fig:trap}
\end{figure}

\begin{figure}[t]
\centering
\begin{tikzpicture}[scale=0.98,line cap=round,line join=round]
  \draw[gray!60] (-0.7,-0.25) rectangle (5.7,2.65);
  \coordinate (p0) at (0,0.2); \coordinate (p1) at (1,2.0);
  \coordinate (p2) at (2,0.6); \coordinate (p3) at (3,2.2);
  \coordinate (p4) at (4,0.4); \coordinate (p5) at (5,1.8);
  \draw[chordred,densely dashed,thick] (-0.7,0.6) -- (0.222,0.6);
  \draw[chordred,very thick] (0.222,0.6) -- (3.889,0.6);
  \draw[chordred,densely dashed,thick] (3.889,0.6) -- (4.143,0.6);
  \draw[chordred,densely dashed,thick] (4.143,0.6) -- (5.7,0.6);
  \draw[thick] (p0)--(p1)--(p2)--(p3)--(p4)--(p5);
  \foreach \p in {p0,p1,p2,p3,p4,p5} \fill (\p) circle (1.3pt);
  \foreach \x in {0.222,3.889,4.143}
     \draw[chordred,fill=white] (\x,0.6) circle (1.5pt);
  \node[below] at (p2) {$v$};
  \node[gray] at (5.45,2.4) {$B$};
  \begin{scope}[xshift=7.3cm,yshift=0.35cm]
    \draw[thick] (0.25,1.9)--(0.55,1.0)--(0.2,0.1);
    \fill (0.55,1.0) circle (1.3pt);
    \draw[chordred,very thick,-{Stealth[length=4pt]}] (0.55,1.0)--(-0.25,1.0);
    \draw[chordred,very thick,-{Stealth[length=4pt]}] (0.55,1.0)--(1.35,1.0);
    \node at (0.55,-0.45) {\small regular};
  \end{scope}
  \begin{scope}[xshift=9.6cm,yshift=0.35cm]
    \draw[thick] (0.05,0.1)--(0.6,1.0)--(1.15,0.1);
    \fill (0.6,1.0) circle (1.3pt);
    \draw[chordred,very thick,-{Stealth[length=4pt]}] (0.6,1.0)--(-0.2,1.0);
    \draw[chordred,very thick,-{Stealth[length=4pt]}] (0.6,1.0)--(1.4,1.0);
    \node at (0.6,-0.45) {\small extremal};
  \end{scope}
  \begin{scope}[xshift=11.9cm,yshift=0.35cm]
    \draw[thick] (0.9,0.1)--(0.6,1.0);
    \fill (0.6,1.0) circle (1.3pt);
    \draw[chordred,very thick,-{Stealth[length=4pt]}] (0.6,1.0)--(-0.2,1.0);
    \draw[chordred,very thick,-{Stealth[length=4pt]}] (0.6,1.0)--(1.4,1.0);
    \node at (0.6,-0.45) {\small endpoint};
  \end{scope}
\end{tikzpicture}
\caption{Left: the horizontal line through a vertex $v$ is cut by the
polyline into five chords. Two of them are anchored at $v$ (solid); the
other three are not anchored (dashed). Right: the two anchored chords at a
regular vertex, at an extremal vertex, and at an endpoint.}
\label{fig:chords}
\end{figure}
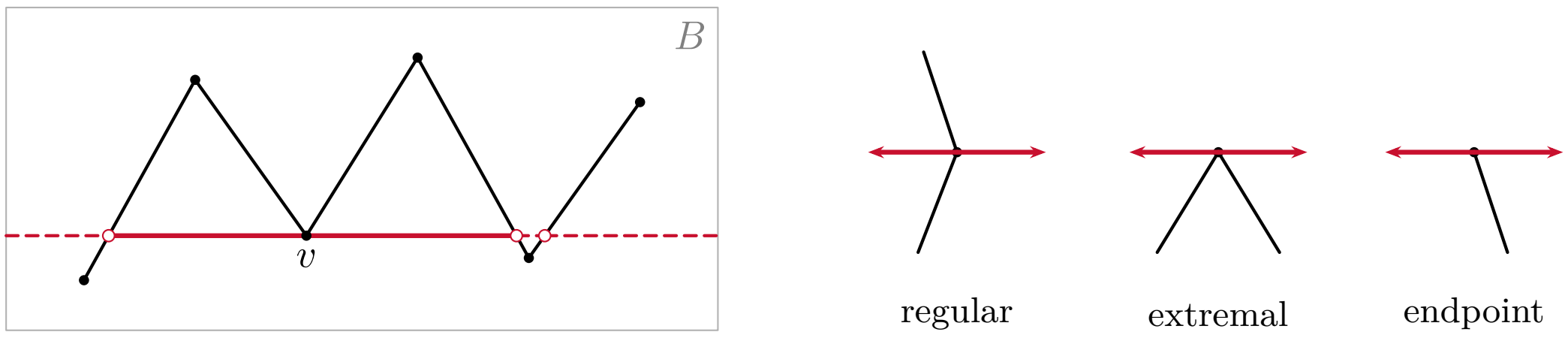

Let $P$ be a polyline, and let $v$ be one of its vertices. The polyline cuts
the horizontal line through $v$, restricted to $B$, into segments. We call
each of these segments a \emph{chord} of $P$.
Exactly two chords have $v$ as an endpoint: one to its left and one to its
right. They are the chords \emph{anchored} at $v$ (Figure~\ref{fig:chords}, left).
The \emph{trapezoidation} $\Trap(P)$ of a polyline $P$ with $m$ edges is the
subdivision of $B$ formed by $P$ and its $2(m+1)$ anchored chords
(Figure~\ref{fig:trap}).

A polyline has two sides, which we treat as distinct: a chord that ends on
the polyline arrives from one of the two sides. A vertex is \emph{extremal}
if both incident edges go up or both go down. The two chords anchored at an
extremal vertex leave on the same side; at any other interior vertex they
leave on opposite sides (Figure~\ref{fig:chords}, right).

\subsection{Subdivisions, cells and weights}

The \emph{initial chords} $X_0(P)$ of a polyline $P$ are the at most six
chords anchored at its first vertex, at its last vertex, and at its highest
vertex.

A \emph{subdivision} of $P$ is a pair $(P,X)$, where $X$ is a set of chords
of $P$ that contains the initial chords. Chords are horizontal and are
stopped by $P$, so they do not cross $P$ or each other. Together with $P$
they subdivide $B$ into \emph{cells}, the connected components of
$B\setminus(P\cup X)$. A chord of $P$ that is not in $X$ lies \emph{inside}
exactly one cell.
The chords at the highest vertex reach the box $B$, so every cell is simply connected, and the chords at the two endpoints separate the two sides of $P$.

The \emph{weight} $w(C)$ of a cell $C$ of $(P,X)$ is the number of anchored
chords of $P$ inside $C$, that is, the number of chords of the trapezoidation
that are still missing from it. If all cells have weight $0$, then $(P,X)$
is the trapezoidation, possibly with some additional chords that are not
anchored. We write $d(C)$ for the number of chords of $X$ on the boundary of
$C$. A cell and its boundary are shown in Figure~\ref{fig:cell}; the
following properties are proved in Appendix~\ref{app:cells}.

\begin{observation}[Cells]\label{obs:cells}
Let $C$ be a cell of a subdivision $(P,X)$.
\begin{enumerate}[(i)]
\item $C$ is simply connected. Its boundary is a closed walk made of chords
of $X$, of segments of the boundary of the box $B$, and of \emph{boundary polylines}:
maximal portions of $P$ between two chords, each of which is a subpolyline
of $P$ seen from one of its two sides.
\item A chord $c$ inside $C$ splits $C$ into two cells $C_1$ and $C_2$. We
have $w(C_1)+w(C_2)=w(C)$ if $c$ is not anchored and $w(C)-1$ if it is.
Every chord on the boundary of $C$ is on the boundary of exactly one of
$C_1$ and $C_2$, and $c$ is on the boundary of both, so
$d(C_1)+d(C_2)=d(C)+2$.
\item If $d(C)\ge 1$, then $C$ has at most $d(C)$ boundary polylines. 
\item The boundary polylines of $C$ have at most $2(w(C)+1)$
edges in total.
\end{enumerate}
\end{observation}

\begin{figure}[tbp]
\centering
\includegraphics[width=.8\textwidth]{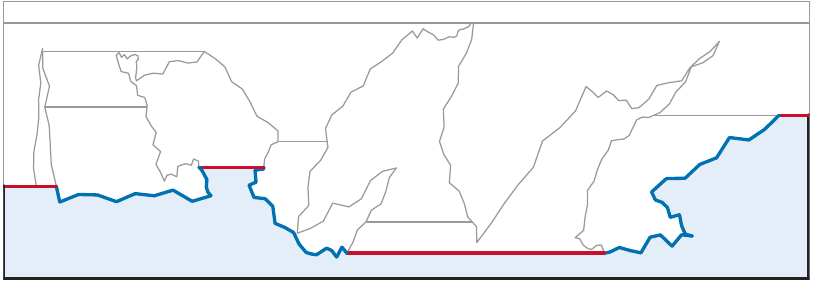}
\caption{A cell of a subdivision of the running example. Its boundary walk consists of five chords (red; the two
on the far left are the two chords anchored at $p_0$), three boundary
polylines (blue) and one segment of the boundary of the box (black).}
\label{fig:cell}
\end{figure}

\subparagraph*{Balanced chords.}
A chord inside a cell $C$ is \emph{weight-balanced} if each of the two cells
into which it splits $C$ has weight at most $\tfrac34w(C)$. It is
\emph{chord-balanced} if each of the two cells has fewer chords on its
boundary than $C$, that is, at most $d(C)-1$.

\begin{lemma}[Balanced chords exist]\label{lem:exists}
Let $C$ be a cell of a subdivision $(P,X)$.
\begin{enumerate}[(a)]
\item If $w(C)\ge1$, then $C$ contains a weight-balanced anchored chord.
\item If $d(C)\ge5$, then $C$ contains a chord-balanced anchored chord.
\end{enumerate}
\end{lemma}

\begin{proofidea}
The anchored chords inside $C$ cut it into $w(C)+1$ trapezoids. These form a
tree, with one edge per chord, and its maximum degree is at most four: a
trapezoid has at most two chords on its upper side and at most two on its
lower side. Part~(a) follows because a tree with $N$ nodes and maximum
degree at most four has an edge whose removal leaves at least $(N-1)/4$
nodes on each side~\cite{jordan,snir-yuster}; part~(b) is similar. See
Appendix~\ref{app:cells}.
\end{proofidea}

By~(b), a cell with five or more chords on its boundary has an anchored
chord inside it. In other words, \emph{a cell of weight $0$ has at most four
chords on its boundary}.

\section{Rough trapezoidations}\label{sec:rough}

Throughout, $K\ge 16$ is a very large constant, a power of two. All that we
require of it, besides $K\ge16$, are the two inequalities stated with \eqref{eq:Q}
and~\eqref{eq:W}, which hold for every sufficiently large $K$. The
constant hidden in $O(\cdot)$ may depend on $K$, except when $K$ itself
appears inside the $O(\cdot)$, as in $O(K)$ or $O(m/K)$: then the hidden
constant is independent of $K$.

\begin{definition}[Rough trapezoidation]\label{def:rough}
Let $P$ be a polyline with $m$ edges. A \emph{rough trapezoidation} of $P$
is a subdivision $R(P)=(P,X)$ such that
\begin{enumerate}[(R1)]
\item every cell has weight at most $m/K$;
\item there are at most $c_0K$ cells;
\item every cell has at most five chords on its boundary.
\end{enumerate}
Here $c_0$ is an absolute constant, independent of $K$; any sufficiently
large value will do.
\end{definition}

A rough trapezoidation $(P,X)$ has constant size: $|X|=O(K)$, since every
chord is on the boundary of a cell, and by Observation~\ref{obs:cells} each
cell has at most five boundary polylines, with $O(m/K+1)$ edges each. We
store it as a list of cells, each with the cyclic list of chords, boundary
polylines and box segments on its boundary; a boundary polyline is given by
its two endpoints and its side. Cells of other subdivisions are stored in
the same way.

\subparagraph*{Small polylines.} We call a polyline \emph{small} if it has
fewer than $8K$ edges. The trapezoidation of a small polyline $P$ is a rough
trapezoidation of $P$: its cells have weight $0$, there are $O(K)$ of them,
and each has at most four chords on its boundary, by
Lemma~\ref{lem:exists}(b). For a small polyline we always take $R(P)=\Trap(P)$, which we compute by brute
force.

\subparagraph*{Separators.}
The \emph{dual graph} of a rough trapezoidation has one node per cell; two
cells are adjacent if their boundaries share a chord or a portion of an edge
of $P$. A \emph{separator} is a set $S$ of cells such that, after the cells
of $S$ have been deleted, every connected component of the dual graph has at
most $V^{2/3}$ cells, where $V$ is the total number of cells. These
components are called \emph{groups}. The dual graph is planar, so the planar
separator theorem applies.

\begin{lemma}[Separators~\cite{lipton-tarjan,frederickson}]\label{lem:separator}
There is a separator with $O(V^{2/3})$ cells.
\end{lemma}

\begin{figure}[tbp]
\centering
\includegraphics[width=\textwidth]{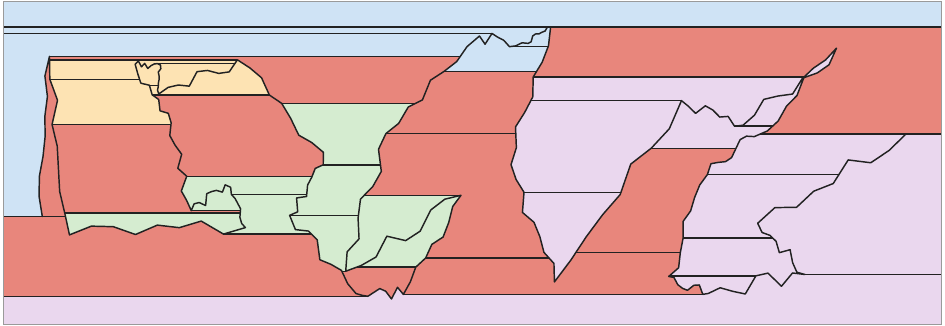}
\caption{A rough trapezoidation of the running example with $K=16$: every
cell has weight at most $256/16=16$. There are $V=41$ cells, and
$V^{2/3}\approx 11.9$. The $11$ red cells form a separator: the other cells
fall into four groups of $5$, $5$, $9$ and $11$ cells (one colour per
group), and cells of different groups never share a chord or a portion of an
edge. We use $K=16$ here for simplicity of presentation; the algorithm
itself requires a much larger value of $K$.}
\label{fig:separator}
\end{figure}

Since $V=O(K)$, any separator algorithm will do, such as repeated application of the Lipton–Tarjan algorithm (Appendix~\ref{app:constants}), and run in $O(1)$ time. Figure~\ref{fig:separator} shows an example.

\subparagraph*{The hierarchy.}
A \emph{hierarchical rough trapezoidation} of a dyadic polyline $P$ consists
of a rough trapezoidation $R(P')$ for every dyadic subpolyline $P'$ of $P$,
including $P$ itself, together with a separator of its dual graph if $P'$ is
not small. The rough trapezoidations are stored in an array indexed by the
level and the position of the dyadic subpolyline, so that the subpolylines of
Observation~\ref{obs:cover} are found in constant time. For $\Proot$ this
takes $O(n)$ space.

\section{The algorithm}\label{sec:algorithm}

Both steps of the algorithm run the same loop, with different thresholds. We
describe the loop, state the two lemmas that make it fast, which are the
subject of Sections~\ref{sec:shooting} and~\ref{sec:search}, and then
analyse the two steps.

\subsection{The loop}

\begin{figure}[tbp]
\centering
\includegraphics[width=\textwidth]{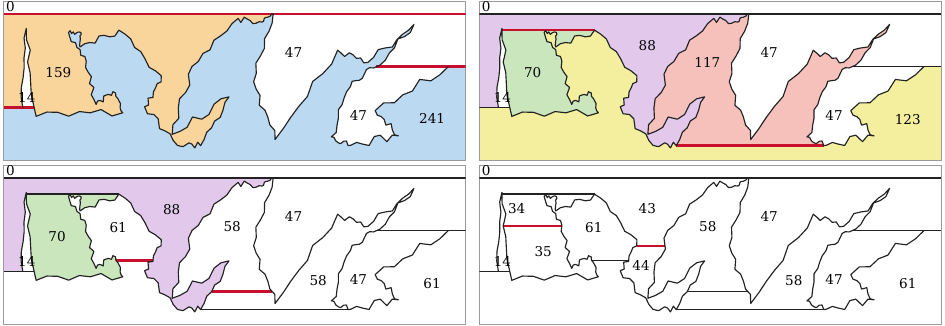}
\caption{$\Refine(\Proot,m/K)$ on the running example, with $m=256$ and
$K=4$. Numbers are cell weights; the cells of weight more than $m/K=64$ are
shaded. Top left: the six initial chords. The other panels: after two, four
and six splits (all weight splits), with the new chords in red. We use
$K=4$ here for simplicity of presentation; the algorithm itself requires a
much larger value of $K$.}
\label{fig:refine}
\end{figure}

The \Refine{} loop (Algorithm~\ref{alg:refine}) takes a dyadic polyline $P$
and a threshold $\tau$. It starts with the initial chords and splits cells
until every cell has at most five chords on its boundary and weight at most
$\tau$. A split along a chord-balanced chord is a \emph{chord split}, and a
split along a weight-balanced chord is a \emph{weight split}. A run is shown
in Figure~\ref{fig:refine}.

\begin{algorithm}[H]
\caption{$\Refine(P,\tau)$}\label{alg:refine}
\begin{algorithmic}[1]
\State $X\gets X_0(P)$
\While{some cell $C$ of $(P,X)$ has $d(C)>5$ or $w(C)>\tau$}
   \If{$d(C)>5$} find a chord-balanced chord $c$ of $C$ \Comment{chord split}
   \Else{} find a weight-balanced chord $c$ of $C$ \Comment{weight split}
   \EndIf
   \State $X\gets X\cup\{c\}$ \Comment{$C$ is split into two cells}
\EndWhile
\State \Return $(P,X)$
\end{algorithmic}
\end{algorithm}

\begin{observation}[The loop]\label{lem:loop}
Consider a run of $\Refine(P,\tau)$ on a polyline $P$ with $m$ edges.
\begin{enumerate}[(i)]
\item Every cell that appears during the run has at most six chords on its
boundary. A chord split is applied only to a cell with exactly six chords on
its boundary; such a cell has weight at least $1$, and it is a cell of
$(P,X_0(P))$ or was created by a weight split.
\item For every $s>0$, at most $(2m+2)/s$ weight splits are applied to
cells of weight in $[s,\frac43s)$.
\end{enumerate}
In particular, the balanced chords that the loop asks for exist, and the
loop terminates.
\end{observation}
The proof is in Appendix~\ref{app:loop}.

\subsection{The two lemmas behind the loop}

The main difficulty is to find balanced chords quickly. Two lemmas make this
possible; they are all we need to analyse both steps, and we prove them in
Sections~\ref{sec:shooting} and~\ref{sec:search}. In a \emph{ray-shooting query} on a polyline $P$, we are given a
point $o$ and a horizontal direction, left or right. The answer to such a query is the first
point of $P$, other than $o$ itself, on the ray from $o$ in that direction,
or the point where the ray reaches the box $B$ if no point of $P$ is hit.

\begin{lemma}[Ray Shooting Lemma]\label{lem:shoot}
Given a hierarchical rough trapezoidation of a dyadic polyline $P$ with $m$
edges, a ray-shooting query on $P$ can be answered in $O(m^{3/4})$ time.
\end{lemma}

Most of the technical work (Section~\ref{sec:search}) goes into proving the second lemma.

\begin{lemma}[Splitting Lemma]\label{lem:splitting}
Let $P$ be a dyadic polyline that is not small, and assume that hierarchical
rough trapezoidations of its two halves are available. Let $C$ be a cell of
a subdivision $(P,X)$, of weight $w\ge1$ and with at most six chords on its
boundary. Then a weight-balanced chord of $C$ can be found, and $C$ can be
split along it, in $O(w^{7/8})$ time. If $C$ has at least five chords on
its boundary, the same holds for a chord-balanced chord of $C$.
\end{lemma}

By Observation~\ref{lem:loop}(i), the Splitting Lemma covers every split of the
\Refine{} loop.
Note that the balanced chord provided by the lemma is not necessarily anchored.

\subsection{Step 1: computing a hierarchical rough trapezoidation}

\begin{lemma}[Step 1]\label{lem:step1}
Let $P$ be a dyadic polyline with $m$ edges that is not small, and assume
that hierarchical rough trapezoidations of its two halves are available.
Then $\Refine(P,m/K)$ returns a rough trapezoidation of $P$, and it can be
carried out in $O(m^{7/8})$ time. Its dual graph and a separator of that
dual graph are then computed in $O(1)$ time.
\end{lemma}

\begin{proof}
Properties~(R1) and~(R3) hold when the loop stops. For~(R2) we count the
splits. A weight split is applied only to a cell of weight more than $m/K$,
and every such weight lies in one of the intervals $[s_i,\frac43s_i)$ with
$s_i=(4/3)^i\,m/K$, for $i=0,1,2,\dots$ By Observation~\ref{lem:loop}(ii), the
number of weight splits is therefore at most
\[
   \sum_{i\ge0}\frac{2m+2}{s_i}
   \;=\;\frac{(2m+2)K}{m}\,\sum_{i\ge0}\Bigl(\frac34\Bigr)^{i}
   \;\le\;16K .
\]
By Observation~\ref{lem:loop}(i), every chord split is applied to one of the at
most six cells of $(P,X_0(P))$ or to one of the two cells created by a
weight split, so there are at most $32K+6$ chord splits. Every split
increases the number of cells by one, so there are $O(K)$ cells at the end.
This is~(R2); we choose the constant $c_0$ of Definition~\ref{def:rough}
accordingly.

Each of these $O(K)$ splits takes $O(m^{7/8})$ time, by the Splitting
Lemma. The initial chords at the two endpoints of $P$ are found by shooting
rays at its two halves, in $O(m^{3/4})$ time by the Ray Shooting Lemma. Those at the highest vertex reach the box $B$; the highest vertices of
all dyadic polylines are computed beforehand, bottom-up, in $O(n)$ time.
\end{proof}

Step~1 of the algorithm computes hierarchical rough trapezoidations of the
two halves of $\Proot$, from the shortest dyadic subpolylines to the
longest: by brute force for the small ones, in $O(1)$ time each, and by
Lemma~\ref{lem:step1} for the others. The time $T(m)$ spent on a dyadic
polyline with $m$ edges and all its dyadic subpolylines thus satisfies
\begin{equation}\label{eq:T}
    T(m)\;\le\;2\,T(m/2)+O(m^{7/8}),
\end{equation}
so $T(m)=O(m)$, and Step~1 takes $O(n)$ time.

\subsection{Step 2: computing the trapezoidation}

Step~2 runs $\Refine(\Proot,0)$ once, on the root polyline; of the proper
dyadic subpolylines it uses only the rough trapezoidations from Step~1. The
loop stops when every cell has weight $0$, so $X$ then contains all anchored
chords, and deleting the others leaves the trapezoidation of $\Proot$. The
number of splits is no longer bounded by a constant, but a split of a cell
of weight $w$ costs only $O(w^{7/8})$, and most splits are applied to light
cells.

\begin{lemma}[Step 2]\label{lem:step2}
Given hierarchical rough trapezoidations of the two halves of\/ $\Proot$,
the call $\Refine(\Proot,0)$ performs $O(n)$ splits and takes $O(n)$ time.
\end{lemma}

\begin{proof}
The initial chords are found in $O(n^{3/4})$ time, as in the proof of
Lemma~\ref{lem:step1}. A weight split is applied only to a cell of weight at
least $1$, and every such weight lies in one of the intervals
$[s_i,\frac43s_i)$ with $s_i=(4/3)^i$, for $i=0,1,2,\dots$ By
Observation~\ref{lem:loop}(ii), at most $(2n+2)(3/4)^i$ weight splits are applied
to cells whose weight lies in the $i$th interval, and by the Splitting Lemma
each of them takes $O\bigl(s_{i+1}^{7/8}\bigr)$ time. So there are at most
$\sum_{i\ge0}(2n+2)(3/4)^i=8n+8$ weight splits, and the total time that they take
is
\[
   O\biggl(\,\sum_{i\ge0}\,(2n+2)\Bigl(\frac34\Bigr)^{i}
        \Bigl(\frac43\Bigr)^{\frac78(i+1)}\biggr)
   \;=\;O(n)\cdot\sum_{i\ge0}\Bigl(\frac34\Bigr)^{i/8}\;=\;O(n).
\]
By Observation~\ref{lem:loop}(i), a chord split is applied to one of the at most
six cells of $(\Proot,X_0(\Proot))$, which takes $O(n^{7/8})$ time, or to
one of the two cells created by a weight split. In the latter case the cell
is not heavier than the cell to which that weight split was applied, so the
bound that we have used for the weight split holds for the chord split as
well. Hence there are at most $2(8n+8)+6$ chord splits, and they take
$O(n)$ time in total.
\end{proof}

\begin{proof}[Proof of Theorem~\ref{thm:main}, assuming Lemmas~\ref{lem:shoot} and~\ref{lem:splitting}]
If $\Proot$ is small, its trapezoidation is computed by brute force.
Otherwise Step~1 takes $O(n)$ time, and $\Refine(\Proot,0)$ takes $O(n)$
time and performs $O(n)$ splits, by Lemma~\ref{lem:step2}; so the chords
that are not anchored are found and deleted in $O(n)$ time. Since $K$ is an
absolute constant, the total time is $O(n)$. The generalizations to
polygons and to triangulations are known and described in Appendix~\ref{sec:wrapup}.
\end{proof}

\section{Ray shooting}\label{sec:shooting}

We now prove the Ray Shooting Lemma (Lemma~\ref{lem:shoot}).

\subparagraph*{The idea.}
A rough trapezoidation $R(P)$ suggests a natural recursion. The point that
we are looking for lies on the boundary of some cell. Each cell has at most
five boundary polylines with about $m/K$ edges, and each of these is covered
by two dyadic subpolylines with about as many edges, on which the query can
be answered recursively. This reduces a query on $P$ to queries on
polylines shorter by a factor of $b\approx K$.

If we had to try all cells, there would be $a\approx K$ of these
subproblems, and they would cover all of $P$, so that $a\ge b$: the
recurrence $Q(m)=a\,Q(m/b)+O(1)$ would give nothing better than checking
all edges. The purpose of the separators we compute is to bring the number of
subproblems below~$b$. It suffices to try the cells of the separator and the
cells of a single group, about $K^{2/3}$ cells in total. Then
$a\approx K^{2/3}$ is smaller than $b$, and the solution $m^{\log_b a}$ of
the recurrence is sublinear. The exponent $\log_b a$ tends to $2/3$ as $K$
grows; we choose $K$ large enough to make it at most $3/4$.

\subparagraph*{Rays on vertex lines.}
Every ray that we shoot lies on the horizontal line through some vertex $v$
of $\Proot$, so it may run along chords of $R(P)$ and pass through $v$. We
fix the following convention. A query carries $v$ with it (every chord is
stored with the vertex on whose line it lies). No other vertex lies on this
line, so every point of $P$ on the ray other than $v$ is an interior point
of an edge that crosses the line. Cells are determined \emph{just above}
the ray: for a point $p$ of the ray that is not on $P$, the \emph{cell
above $p$} is the cell of $R(P)$ that contains the points directly above
$p$ and sufficiently close to it. Seen from just above, only the edges that
go up from $v$ are visible at $v$, and a local maximum is not visible at
all; every call therefore checks directly whether $v$ is a vertex of $P$ on
the ray. Details are in Appendix~\ref{sec:wrapup}.

\subparagraph*{The algorithm.}
If $P$ is small, we check all its edges. Otherwise we use
Algorithm~\ref{alg:shoot}, in which \emph{shooting at} a boundary polyline
$\beta$ of a cell of $R(P)$ means: cover $\beta$ by at most two proper
dyadic subpolylines of $P$ (Observation~\ref{obs:cover}), answer the query
recursively on each, and keep the nearer answer. This may report a point of
$P$ outside $\beta$, which does no harm.

\begin{algorithm}[H]
\caption{$\Shoot(P,o,\text{direction})$ for $P$ not small, with
separator $S$ of $R(P)$}\label{alg:shoot}
\begin{algorithmic}[1]
\State\label{line:sep} shoot at every boundary polyline of every cell of $S$; let $h$ be the
nearest point found, or $v$ if $v$ is a vertex of $P$ on the ray and is nearer
\State\label{line:cell} let $F$ be the cell of $R(P)$ above the points of the ray just
before $h$
\If{$F\in S$}
  \State\Return $h$
\Else
  \State\label{line:group} shoot at every boundary polyline of every cell in the group of $F$
  \State\Return the nearest of all points found, including $h$
\EndIf
\end{algorithmic}
\end{algorithm}

If nothing is found in line~\ref{line:sep}, then $h$ is the
point where the ray reaches the box. In line~\ref{line:cell} the cell $F$ is
found by scanning the $O(K)$ chords, boundary polylines and box segments of
$R(P)$ for the one that bounds, at $h$, the cell just above the ray
(Appendix~\ref{sec:wrapup}).

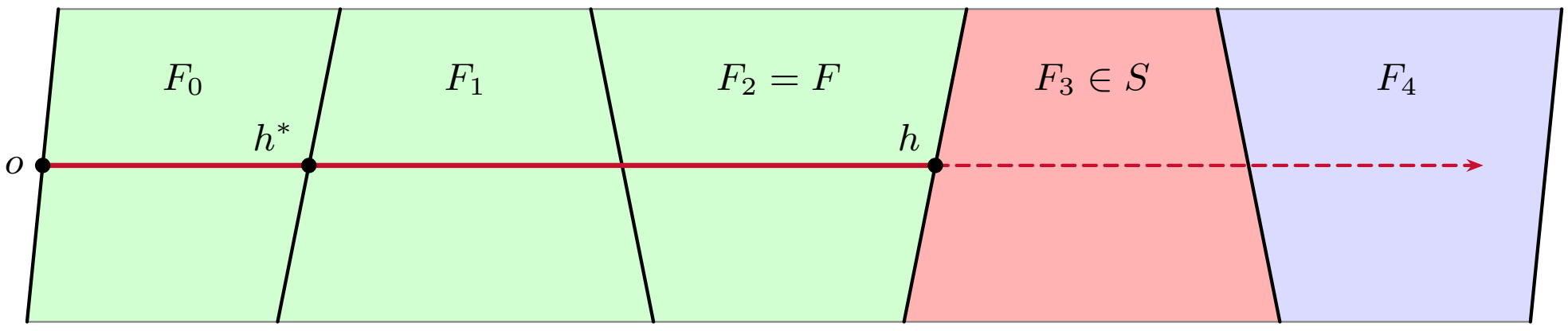
\begin{figure}[tbp]
\centering
\begin{tikzpicture}[scale=1.3,line cap=round,line join=round,font=\small]
  \fill[green!18] (0.2,0)--(1.8,0)--(2.2,2)--(0.4,2)--cycle;
  \fill[green!18] (1.8,0)--(4.2,0)--(3.8,2)--(2.2,2)--cycle;
  \fill[green!18] (4.2,0)--(5.8,0)--(6.2,2)--(3.8,2)--cycle;
  \fill[red!30]   (5.8,0)--(8.2,0)--(7.8,2)--(6.2,2)--cycle;
  \fill[blue!14]  (8.2,0)--(9.8,0)--(10.0,2)--(7.8,2)--cycle;
  \draw[gray] (0.2,0)--(9.8,0) (0.4,2)--(10.0,2);
  \draw[thick] (0.2,0)--(0.4,2) (1.8,0)--(2.2,2) (4.2,0)--(3.8,2)
               (5.8,0)--(6.2,2) (8.2,0)--(7.8,2) (9.8,0)--(10.0,2);
  \draw[chordred,very thick] (0.3,1)--(6.0,1);
  \draw[chordred,thick,densely dashed,-{Stealth[length=4pt]}] (6.0,1)--(9.5,1);
  \fill (0.3,1) circle (1.4pt) node[left=1pt] {$o$};
  \fill (2.0,1) circle (1.4pt) node[above left=0pt] {$h^*$};
  \fill (6.0,1) circle (1.4pt) node[above left=0pt] {$h$};
  \node at (1.2,1.55) {$F_0$};
  \node at (3.0,1.55) {$F_1$};
  \node at (5.0,1.55) {$F_2=F$};
  \node at (7.0,1.55) {$F_3\in S$};
  \node at (8.95,1.55) {$F_4$};
\end{tikzpicture}
\caption{The proof of the Ray Shooting Lemma, schematically. The black
segments are edges of $P$. Line~\ref{line:sep} finds the point $h$ where the
ray enters the separator cell $F_3$ (red), or an earlier point. The cells
$F_0,F_1,F_2$ passed just above the ray before $h$ belong to the same group
(green), so
line~\ref{line:group} shoots at the boundary of $F_0$, on which the answer
$h^*$ lies.}
\label{fig:shoot}
\end{figure}

\begin{proof}[Proof of Lemma~\ref{lem:shoot}]
\emph{Correctness.} Let $h^*$ be the correct answer. By induction, the
recursive calls on shorter polylines are answered correctly. Every point
found by the algorithm lies on $P$ and on the ray, or is the point where the
ray reaches the box, so none of them comes before $h^*$, and it suffices to
show that $h^*$ is among them. If $h^*=h$ there is nothing to show.
Otherwise $h^*$ is a point of $P$ that comes before $h$. It is not $v$,
which was considered in line~\ref{line:sep}, so it is an interior point of an
edge $e$ that crosses the line of the ray.

We follow the ray from $o$ to $h$ just above it (Figure~\ref{fig:shoot}). Let
$\sigma$ be a segment of the ray that starts before $h^*$ and ends before
$h$, after all other points of $P$ on the ray that come before $h$, and let
$\sigma^+$ be $\sigma$ translated upwards by a sufficiently small amount. Then
$\sigma^+$ lies on no vertex line, so it meets no chord and no vertex. The
only edges that it meets are the edges that cross $\sigma$ and, if $v$ lies
on $\sigma$, the edges that go up from $v$; it crosses each of them once,
in the order in which they meet the ray, and the first one is $e$. So
$\sigma^+$ passes through a sequence of cells $F_0,F_1,\dots,F_r=F$, from
each to the next by crossing an edge of $P$, and consecutive cells are
adjacent in the dual graph. Whenever $\sigma^+$ crosses an edge, this edge
meets the ray at a point $q$ that comes before $h$. No vertex line passes
between $q$ and the crossing point, so no chord ends there, and $q$ lies on
a boundary polyline of the cell that $\sigma^+$ leaves and on a boundary
polyline of the cell that it enters, possibly as an endpoint. In particular, $h^*$ lies on a
boundary polyline of $F_0$, and shooting at this boundary polyline finds
$h^*$.

If none of $F_0,\dots,F_r$ is in $S$, they all belong to one group, the
group of $F$, and the algorithm shoots at the boundary polylines of $F_0$ in
line~\ref{line:group}. Otherwise let $F_i$ be the first cell of the sequence
in $S$. If $i\ge1$, then $\sigma^+$ enters $F_i$ across an edge that meets
the ray at a point $q$ of a boundary polyline of $F_i$, and $q$ comes before
$h$; but line~\ref{line:sep} shoots at this boundary polyline and finds $q$
or an earlier point, which contradicts the choice of $h$. So $i=0$, and the
algorithm shoots at the boundary polylines of $F_0$ in line~\ref{line:sep}.

\emph{Running time.} Let $Q(m)$ be the largest time that a query can take
on a dyadic polyline with at most $m$ edges. For a small polyline this is
$O(1)$. For a polyline that is not small, the algorithm shoots at the
boundary polylines of the $O(K^{2/3})$ cells of $S$ and of the $O(K^{2/3})$
cells of one group. Each cell has at most five boundary polylines with
$O(m/K)$ edges, and each of these is covered by two dyadic subpolylines with
$O(m/K)$ edges. Everything else, including the check of $v$, takes $O(1)$ time. So there is an absolute
constant $c$ such that
\begin{equation}\label{eq:Q}
  Q(m)\;\le\;a\,Q(m/b)+O(1),
  \qquad\text{where } a=c\,K^{2/3} \text{ and } b=K/c .
\end{equation}
If $K$ is so large that $a\le\frac12\,b^{3/4}$, which holds for all
sufficiently large $K$ because $a\,b^{-3/4}=O(K^{-1/12})$, then
$Q(m)=O(m^{3/4})$ follows by induction on $m$.
\end{proof}

\section{Finding a balanced chord}\label{sec:search}

We now prove the Splitting Lemma (Lemma~\ref{lem:splitting}). Throughout this
section, $P$ is a dyadic polyline that is not small, hierarchical rough
trapezoidations of its two halves are available, and $C$ is a cell of a
subdivision $(P,X)$, of weight $w\ge 1$ and with at most six chords on its
boundary. Weight-balanced and chord-balanced chords are found by the same
algorithm, so we fix one of the two kinds, and \emph{balanced} means
balanced of this kind. We use only two properties of balanced chords: some
balanced chord is anchored (Lemma~\ref{lem:exists}), and a chord that is not
balanced tells us on which of its two sides the balanced chords are
(Lemma~\ref{lem:heavyside}).

\subsection{Testing a chord}

Let $x$ be a point on the boundary of $C$, and fix a horizontal direction
that points from $x$ into $C$. To \emph{test} the chord $c$ that leaves $x$
in that direction is to compute its other endpoint, and the weights and
numbers of boundary chords of the two cells into which $c$ splits $C$.

\begin{lemma}[Test]\label{lem:test}
A test takes $O(w^{3/4})$ time.
\end{lemma}

\begin{proofidea}
The other endpoint of $c$ lies on a boundary polyline of $C$ or on the box.
By Observation~\ref{obs:cells}, $C$ has at most six boundary polylines, with
$O(w)$ edges each, and each of them is covered by at most two proper dyadic
subpolylines of $P$ with $O(w)$ edges (Observation~\ref{obs:cover}). We
answer a ray-shooting query on each of these at most twelve polylines
(Lemma~\ref{lem:shoot}) and keep the nearest answer. The weights of the two
new cells are then read off from prefix counts along $\Proot$, in $O(1)$
time; see Appendix~\ref{app:test}.
\end{proofidea}

If the tested chord $c$ is balanced, we are done. Otherwise one of the two
cells into which $c$ splits $C$ is too big, and we call it the \emph{heavy
side} of $c$. If we are looking for a weight-balanced chord, it is the cell
of weight more than $\tfrac34w$; if we are looking for a chord-balanced
chord, it is the cell with at least $d(C)$ chords on its boundary.

\begin{lemma}[Heavy side]\label{lem:heavyside}
If a chord $c$ inside $C$ is not balanced, then exactly one of the two cells
into which it splits $C$ is a heavy side of $c$, and all balanced chords of
$C$ lie inside it.
\end{lemma}

\begin{proof}
Let $C_1$ be a heavy side of $c$, and $C_2$ the other cell. A chord $c'$
inside $C_2$ splits $C$ into two cells, one of which contains $C_1$; call it
$C'$. Then $w(C')\ge w(C_1)$, and $d(C')\ge d(C_1)$, since every chord on
the boundary of $C_1$ except $c$ is on the boundary of $C'$, and so is $c'$.
So $C'$ is too big, and $c'$ is not balanced. Hence all balanced chords of
$C$ lie inside $C_1$. One exists (Lemma~\ref{lem:exists}) and cannot lie
inside both cells, so $C_2$ is not a heavy side.
\end{proof}

\subsection{The algorithm}

By Lemma~\ref{lem:exists}, some anchored chord inside $C$ is balanced, but we
cannot afford to test all of them. Instead we test only chords of the rough trapezoidations of shorter dyadic polylines, and use their heavy
sides to narrow down where the balanced chords are.

The algorithm works in rounds. It maintains a \emph{current cell} $D$ inside
$C$ that contains all balanced chords of $C$; initially $D=C$. In each round
it tests a constant number of chords for each boundary polyline of $D$. If
one of them is balanced, it is returned. Otherwise the tested chords cut $D$
into \emph{sub-cells}, and the one sub-cell that lies on the heavy side of
every tested chord becomes the new current cell. Tested chords are not
added to $X$.

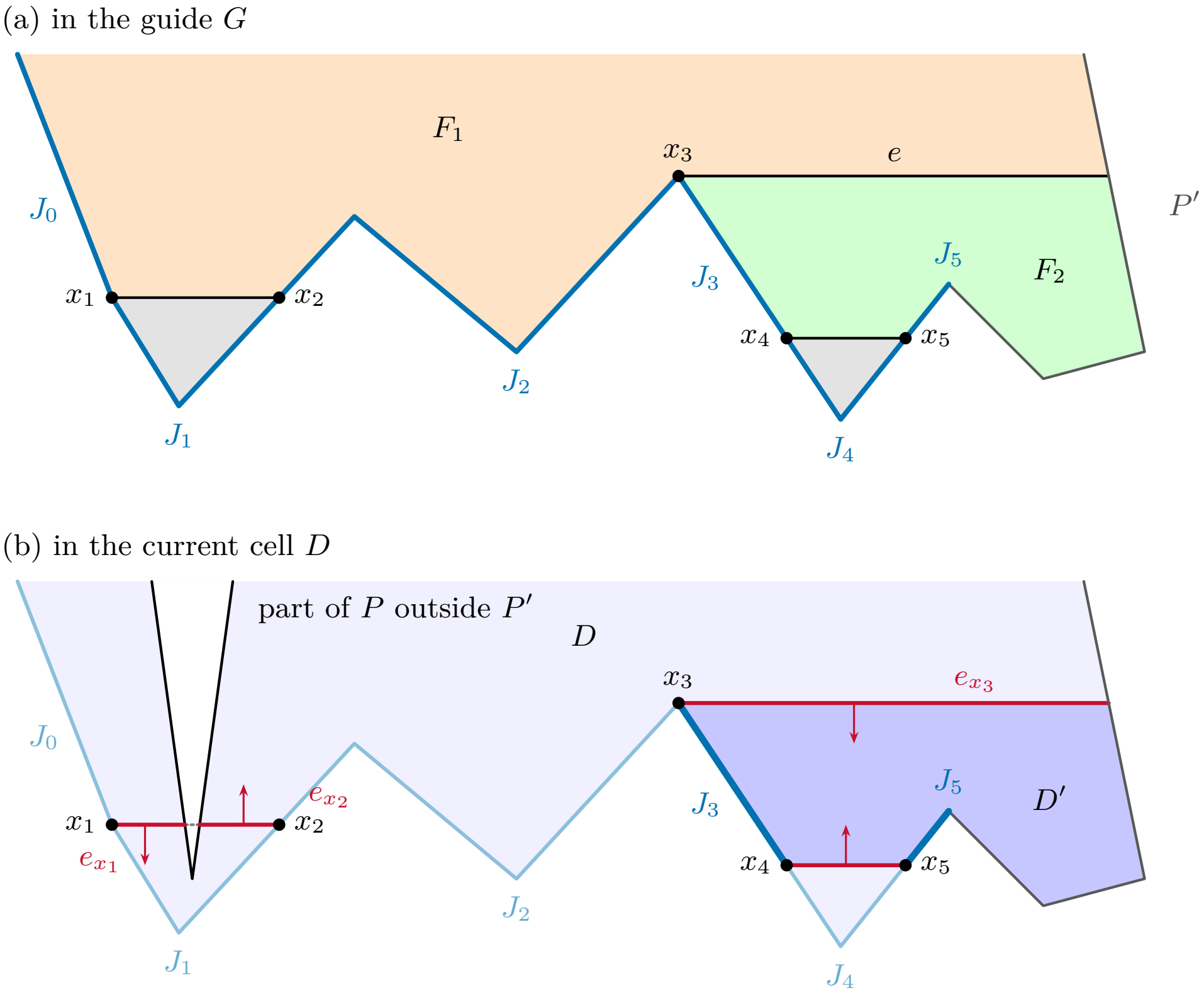
\begin{figure}[t]
\centering
\begin{tikzpicture}[scale=1.42,line cap=round,line join=round,font=\small]
  \newcommand{\LocCoords}{
    \coordinate (A) at (0.106,3.1);   \coordinate (B) at (1.3,0.5);
    \coordinate (Cc) at (2.6,1.9);\coordinate (D) at (3.8,0.9);
    \coordinate (E) at (5.0,2.2); \coordinate (F) at (6.2,0.4);
    \coordinate (G) at (7.0,1.4); \coordinate (H) at (7.7,0.7);
    \coordinate (Kk) at (8.45,0.9);\coordinate (L) at (8.0,3.1);
    \coordinate (x1) at (0.805,1.3); \coordinate (x2) at (2.043,1.3);
    \coordinate (x4) at (5.8,1.0);   \coordinate (x5) at (6.68,1.0);
    \coordinate (z3) at (8.184,2.2);
  }
  \begin{scope}
    \LocCoords
    \fill[orange!22] (A)--(x1)--(x2)--(Cc)--(D)--(E)--(z3)--(L)--cycle;
    \fill[green!18]  (E)--(x4)--(x5)--(G)--(H)--(Kk)--(z3)--cycle;
    \fill[gray!22]   (x1)--(B)--(x2)--cycle;
    \fill[gray!22]   (x4)--(F)--(x5)--cycle;
    \draw[thick] (x1)--(x2) (E)--(z3) (x4)--(x5);
    \draw[gray!70!black,thick] (G)--(H)--(Kk)--(L);
    \draw[polyblue,line width=1.5pt] (A)--(x1)--(B)--(Cc)--(D)--(E)--(F)--(G);
    \foreach \p/\pos/\lab in {x1/left/x_1,x2/right/x_2,E/above/x_3,x4/left/x_4,x5/right/x_5}
       {\fill (\p) circle (1.3pt); \node[\pos=1pt] at (\p) {$\lab$};}
    \node[polyblue] at (0.3,1.95) {$J_0$};
    \node[polyblue] at (1.3,0.28) {$J_1$};
    \node[polyblue] at (3.8,0.68) {$J_2$};
    \node[polyblue] at (5.2,1.45) {$J_3$};
    \node[polyblue] at (6.2,0.18) {$J_4$};
    \node[polyblue] at (7.0,1.62) {$J_5$};
    \node at (3.3,2.55) {$F_1$};
    \node at (7.75,1.5) {$F_2$};
    \node at (6.6,2.36) {$e$};
    \node[gray!60!black] at (8.75,2.0) {$P'$};
    \node[anchor=west] at (-0.1,3.35) {(a) in the guide $G$};
  \end{scope}
  \begin{scope}[yshift=-3.9cm]
    \LocCoords
    \fill[blue!6] (A)--(x1)--(B)--(Cc)--(D)--(E)--(F)--(G)--(H)--(Kk)--(L)--cycle;
    \fill[white] (1.1,3.1)--(1.4,0.9)--(1.7,3.1)--cycle;
    \fill[blue!22] (E)--(x4)--(x5)--(G)--(H)--(Kk)--(z3)--cycle;
    \draw[thick] (1.1,3.1)--(1.4,0.9)--(1.7,3.1);
    \draw[gray,densely dotted,thick] (1.345,1.3)--(1.455,1.3);
    \draw[chordred,very thick] (x1)--(1.345,1.3) (1.455,1.3)--(x2) (E)--(z3) (x4)--(x5);
    \foreach \x/\y/\d in {1.05/1.3/-1,1.78/1.3/1,6.3/2.2/-1,6.24/1.0/1}
       \draw[chordred,-{Stealth[length=3.5pt]},semithick] (\x,\y)--(\x,\y+0.3*\d);
    \draw[gray!70!black,thick] (G)--(H)--(Kk)--(L);
    \draw[polyblue!45,line width=1.1pt] (A)--(x1)--(B)--(Cc)--(D)--(E) (x4)--(F)--(x5);
    \draw[polyblue,line width=2pt] (E)--(x4) (x5)--(G);
    \foreach \p/\pos/\lab in {x1/left/x_1,x2/right/x_2,E/above/x_3,x4/left/x_4,x5/right/x_5}
       {\fill (\p) circle (1.3pt); \node[\pos=1pt] at (\p) {$\lab$};}
    \node[polyblue!60] at (0.3,1.95) {$J_0$};
    \node[polyblue!60] at (1.3,0.28) {$J_1$};
    \node[polyblue!60] at (3.8,0.68) {$J_2$};
    \node[polyblue] at (5.2,1.45) {$J_3$};
    \node[polyblue!60] at (6.2,0.18) {$J_4$};
    \node[polyblue] at (7.0,1.62) {$J_5$};
    \node at (4.3,2.7) {$D$};
    \node at (7.75,1.5) {$D'$};
    \node[chordred] at (7.2,2.36) {$e_{x_3}$};
    \node[chordred] at (0.72,1.02) {$e_{x_1}$};
    \node[chordred] at (2.42,1.5) {$e_{x_2}$};
    \node[anchor=west] at (1.8,2.9) {part of $P$ outside $P'$};
    \node[anchor=west] at (-0.1,3.35) {(b) in the current cell $D$};
  \end{scope}
\end{tikzpicture}
\caption{One round, seen from one guide. (a)~The guide $G=R(P')$ of a dyadic
subpolyline $P'$: three of its chords end on $I=\beta\cap P'$ (blue), at the
cut points $x_1,\dots,x_5$, which cut $I$ into the pieces $J_0,\dots,J_5$.
(b)~The same portion of $P$ seen from the current cell $D$, where a part of
$P$ outside $P'$ blocks the chord $x_1x_2$. One chord is shot from each cut
point (red); the arrows point to their heavy sides. The sub-cell $D'$ on the
heavy side of all of them (darker) meets $I$ only along $J_3$ and $J_5$, two
pieces on the boundary of the same cell $F_2$ of the guide.}
\label{fig:lemma}
\end{figure}

The chords to test are chosen as follows (Figure~\ref{fig:lemma}). Each
boundary polyline $\beta$ of $D$ is covered by at most two proper dyadic
subpolylines of $P$ (Observation~\ref{obs:cover}). Let $P'$ be one of them;
its rough trapezoidation $R(P')$ is a \emph{guide}. Let $e$ be a chord
of the guide that has an endpoint $x$ on $\beta$, and suppose that $e$
\emph{leaves $x$ into $D$}, that is, near $x$ it lies inside $D$. Then we
test the chord of $P$ that leaves $x$ in the direction of $e$, which we
denote by $e_x$. Since $P$ contains $P'$, the chord $e_x$ is an initial part
of $e$. It is shorter than $e$ if some part of $P$ outside $P'$ blocks $e$,
as for $x_1x_2$ in Figure~\ref{fig:lemma}. It lies inside $C$ and is tested
as in Lemma~\ref{lem:test}.

\begin{algorithm}[H]
\caption{Finding a balanced chord of $C$}\label{alg:search}
\begin{algorithmic}[1]
\State $D\gets C$
\Loop
  \ForAll{boundary polylines $\beta$ of $D$ and dyadic subpolylines $P'$ that cover $\beta$}
     \ForAll{\label{line:cut}chords $e$ of $R(P')$ and endpoints $x$ of $e$ on $\beta$ where $e$ leaves $x$ into $D$}
        \State\label{line:shoot} test the chord $e_x$; if it is balanced, \Return it
     \EndFor
  \EndFor
  \State\label{line:shrink} $D\gets$ the sub-cell that lies on the heavy side of every chord
  tested in this round
\EndLoop
\end{algorithmic}
\end{algorithm}

The current cell $D$ is a cell of the subdivision of $P$ formed by $X$ and
the chords tested so far, so Observation~\ref{obs:cells} applies to it. Its
boundary polylines are portions of those of $C$, and they are all that the
algorithm stores of $D$. Note that $e_x$ need not be anchored, even if $e$
is: if $x$ is not the anchor of $e$, and $e$ is blocked, then neither
endpoint of $e_x$ is a vertex, as for $e_{x_2}$ in Figure~\ref{fig:lemma}.

\subparagraph*{Correctness.}
Suppose that all balanced chords of $C$ lie inside $D$ when a round begins,
and that no chord tested in this round is balanced. Then every balanced
chord lies inside some sub-cell, and by Lemma~\ref{lem:heavyside} this
sub-cell lies on the heavy side of every tested chord. There is only one
such sub-cell, because any two sub-cells are separated by a tested chord. So
line~\ref{line:shrink} is well defined, and by induction $D$ always contains
all balanced chords of $C$.

The algorithm also stops. By Lemma~\ref{lem:exists} there exists a balanced chord $r$
of $C$ that is anchored, say at the vertex $v$, and it lies inside $D$. So $v$
lies on a boundary polyline $\beta$ of $D$, and thus on a subpolyline $P'$
that covers $\beta$. If $P'$ is small, its guide is the trapezoidation of
$P'$ and contains the chord of $P'$ anchored at $v$ in the direction of $r$,
so $r$ is tested in line~\ref{line:shoot}. Hence a balanced chord is
returned, at the latest, in the first round in which all subpolylines used
are small. By Observation~\ref{obs:cover}, this happens as soon as every
boundary polyline of $D$ has at most $4K$ edges.

\subsection{Bounding the number of tests}\label{sec:shrink}

It remains to bound the number of tests. The current cell $D$ is bounded by
chords of $X$ and by tested chords, and $d(D)$ counts both. Let $\ell(D)$ be
the largest number of edges of one of its boundary polylines. By
Observation~\ref{obs:cells}(iii), $D$ has at most $d(D)$ boundary polylines,
so a round uses at most $2d(D)$ guides and tests $O(K\,d(D))$ chords. The analysis rests on the following lemma: from one round to the next,
$\ell$ decreases by a factor of about $K$, while $d$ increases only by a
constant factor that does not depend on $K$.

\begin{lemma}[One round]\label{lem:round}
There is an absolute constant $c$ such that every sub-cell $D'$ of $D$ at
the end of a round satisfies
\[
   d(D')\;\le\;c\cdot d(D)
   \qquad\text{and}\qquad
   \ell(D')\;\le\;c\,\Bigl(\frac{\ell(D)}{K}+1\Bigr) .
\]
\end{lemma}

The second bound is easy, since the tested chords cut the boundary polylines of
$D$ wherever a chord of a guide ends, and what remains between two such
points lies in a single boundary polyline of a cell of the guide. For the first bound we use the fact that, \emph{seen from one guide, a sub-cell is
next to only one cell of that guide.} Only the at most five chords on the
boundary of that cell can then contribute to the boundary of the sub-cell.

To make this precise, fix a round, a boundary polyline $\beta$ of the
current cell $D$, and one of the dyadic subpolylines $P'$ that cover it,
with its guide $G=R(P')$. Let $I=\beta\cap P'$, regarded as a portion of the
boundary of $D$. A \emph{cut point} is a point $x$ of $I$ as in
line~\ref{line:cut} of the algorithm: a chord $e$ of $G$ ends at $x$ and
leaves $x$ into $D$. We say that the tested chord $e_x$ is \emph{shot from}
$x$. The cut points cut $I$ into \emph{pieces} (Figure~\ref{fig:lemma}). No
chord of $G$ ends in the interior of a piece, so every piece lies on the
boundary of a single cell of $G$, within one of its boundary polylines.

\begin{lemma}[Localization]\label{lem:localization}
Two pieces of $I$ that lie on the boundaries of different cells of $G$ lie
on different sides of some chord shot from a cut point of $I$.
\end{lemma}

In Figure~\ref{fig:lemma}, the pieces $J_0$ and $J_3$ lie on the boundaries
of the cells $F_1$ and $F_2$ of the guide, and they are separated in $D$ by
the chord shot from $x_3$. A sub-cell lies on one side of every tested
chord. The lemma says that all pieces of $I$ that have a portion on the
boundary of a given sub-cell lie on the boundary of the same cell of $G$.

\begin{proofidea}[Proof idea for Lemma~\ref{lem:localization}]
Consider the cut points between the two pieces. If each chord of $G$ at one
of these cut points ended at another one of them, the chords would pair them
up, and following the chords along $I$ would show that the two pieces lie on
the boundary of the same cell of $G$. So some chord $e$ of $G$ at a cut
point $x$ between the two pieces ends elsewhere. The chord $e_x$ shot from
$x$ then has exactly one endpoint on the portion of the boundary of $D$
between the two pieces, and it separates them, because $D$ is simply
connected.
\end{proofidea}

\begin{proofidea}[Proof idea for Lemma~\ref{lem:round}]
A boundary polyline of $D'$ contains no cut point in its interior. So it
lies within a single piece, and thus within one boundary polyline of a cell
of a guide, which has $O(\ell(D)/K+1)$ edges. For the chords, fix one of
the at most $2d(D)$ guides. By Lemma~\ref{lem:localization}, all its pieces
next to $D'$ lie on the boundary of the same cell $F$ of the guide. So the
tested chords on the boundary of $D'$ suggested by this guide were shot from
the endpoints of the at most five chords on the boundary of $F$. Both lemmas
are proved in Appendix~\ref{app:round}.
\end{proofidea}

\subsection{Running time}

\begin{proof}[Proof of the Splitting Lemma (Lemma~\ref{lem:splitting})]
Algorithm~\ref{alg:search} returns a balanced chord of $C$, as we have seen.
To count the tests, let $D_0=C,D_1,D_2,\dots$ be the successive current
cells, and write $d_t=d(D_t)$ and $\ell_t=\ell(D_t)$. We have $d_0\le6$, and
$\ell_0=O(w)$ by Observation~\ref{obs:cells}(iv). In round $t$ there are at
most $2d_t$ guides, each with $O(K)$ chords, so $O(K\,d_t)$ chords are
tested. Suppose that round $t$ is not the last one. Then $\ell_t>4K$, as we
have seen, so $\ell_t/K+1<2\ell_t/K$, and
Lemma~\ref{lem:round} gives $d_{t+1}\le c\,d_t$ and
$\ell_{t+1}\le 2c\,\ell_t/K$. Hence
\begin{equation}\label{eq:W}
   d_{t+1}\,\ell_{t+1}^{1/8}\;\le\;c\,\Bigl(\frac{2c}{K}\Bigr)^{1/8}\,
   d_t\,\ell_t^{1/8}\;\le\;\frac12\,d_t\,\ell_t^{1/8},
\end{equation}
provided that $K$ is so large that $c\cdot(2c/K)^{1/8}\le\frac12$, that is,
$K\ge(2c)^9$.
Since $\ell_t\ge1$, it follows that $d_t\le 2^{-t}\,d_0\,\ell_0^{1/8}=
O(2^{-t}w^{1/8})$. So $O(w^{1/8})$ chords are tested over all rounds. By
Lemma~\ref{lem:test} each test takes $O(w^{3/4})$ time, so the tests take
$O(w^{7/8})$ time in total. The remaining work is dominated by this; see
Appendix~\ref{app:round}.
\end{proof}

\subparagraph*{The choice of $K$.} Write $c_Q$ and $c_W$ for the absolute
constants $c$ in~\eqref{eq:Q} and~\eqref{eq:W}, and let $K$ be the smallest
power of two with $K\ge\max\{16,\;2^{12}c_Q^{21},\;(2c_W)^9\}$. The second
term gives $a\le\frac12 b^{3/4}$ in~\eqref{eq:Q} and the third gives
$c_W(2c_W/K)^{1/8}\le\frac12$ in~\eqref{eq:W}. $K$ is very large, and we
have made no attempt to optimize it. Appendix~\ref{app:constants} works out
one possible set of values for all the constants, which gives $K=2^{258}$.

\bibliography{references}

\section*{AI Statement}

The paper was written with the assistance of LLM tools (different publicly available versions of ChatGPT and Claude), over multiple independent sessions. They assisted in all stages, from the design of the algorithm and proofs to the write-up. The authors have spent a considerable amount of time and effort to further tweak the algorithm, simplify the arguments and improve the exposition. We take full responsibility for the contents of the paper.

\appendix

\section{Omitted proofs}\label{app:proofs}

\subsection{Cells, regions and balanced chords}\label{app:cells}

\begin{proof}[Proof of Observation~\ref{obs:cover}]
Let $L$ be the smallest power of two with $L\ge t$, or $L=m/2$ if that is
smaller; so $L<2t$. The proper dyadic subpolylines with $L$ edges partition
$P$ into consecutive blocks. If $L\ge t$ then $\beta$ meets at most two of
them; otherwise there are only two.
\end{proof}

\begin{proof}[Proof of Observation~\ref{obs:cells}]
\begin{enumerate}[(i)]
\item Every chord has an endpoint on $P$, and the chords at the highest vertex
of $P$ join $P$ to the boundary of $B$. So $P\cup X$ together with the
boundary of $B$ is connected, and the cells, which are the bounded
components of its complement, are simply connected. A boundary polyline
cannot pass around an endpoint of $P$, because the chords anchored there are
initial chords and thus belong to $X$; so it stays on one side of $P$.
\item Since $C$ is simply connected and $c$ joins two points of its
boundary, $c$ splits $C$ into two cells. Every anchored chord inside $C$,
except $c$ itself, lies inside one of them. The chord $c$ ends on $P$ or on
the boundary of $B$, and not in the interior of another chord. So a chord on
the boundary of $C$ is not cut by $c$, and it is on the boundary of exactly
one of the two cells.
\item Between two consecutive chords of the boundary walk there is one
boundary polyline, one segment of the boundary of $B$, or nothing.
\item By~(ii), the $w(C)$ anchored chords inside $C$ cut it into $w(C)+1$
regions. No anchored chord passes through a region, so each region lies in a
single trapezoid of $\Trap(P)$ and has portions of at most two edges of $P$
on its boundary, one on its left and one on its right. Every portion of an
edge on the boundary of $C$ is on the boundary of at least one region.\qedhere
\end{enumerate}
\end{proof}

\subparagraph*{Regions.}
As in the proof of Observation~\ref{obs:cells}(iv), the $w(C)$ anchored
chords inside a cell $C$ cut it into $w(C)+1$ \emph{regions}. The
\emph{region tree} of $C$ has one node per region and one edge per anchored
chord inside $C$, joining the two regions that the chord separates.

\begin{observation}[Regions]\label{obs:regions}
Let $C$ be a cell of a subdivision $(P,X)$.
\begin{enumerate}[(i)]
\item The region tree of $C$ is a tree.
\item Every chord on the boundary of $C$ is on the boundary of exactly one
region.
\item Every region has at most four chords on its boundary: at most two on
its upper side and at most two on its lower side. This counts the anchored
chords inside $C$ as well as the chords on the boundary of $C$.
\end{enumerate}
\end{observation}

\begin{proof}
Parts~(i) and~(ii) follow from Observation~\ref{obs:cells}(ii), applied to
the anchored chords inside $C$ one after the other: each of them splits one
of the current pieces of $C$ into two, and every chord on the boundary of
that piece is then on the boundary of exactly one of the two.

For~(iii), recall that a region lies in a single trapezoid of $\Trap(P)$. It
is cut out of this trapezoid by chords of $X$ that are not anchored, and
each of these crosses the trapezoid from its left side to its right side. So
a region is itself a trapezoid, possibly degenerate, with a horizontal upper
side and a horizontal lower side, and all chords on its boundary lie on
these two sides.

Consider the upper side, and suppose that there is a chord on it. Every
chord lies on the horizontal line through a vertex, so the upper side lies
on the horizontal line through some vertex $v$; no other vertex lies on this
line, because no two vertices have the same $y$-coordinate. Two consecutive
chords on the upper side are separated by a point $q$ of $P$. The region
lies directly below $q$ and contains no point of $P$, so no edge of $P$ goes
down from $q$. Since $P$ has no horizontal edges, $q$ is a vertex, and thus
$q=v$. Hence there are at most two chords on the upper side, one on each
side of~$v$. The same argument applies to the lower side.
\end{proof}

\begin{figure}[tbp]
\centering
\begin{tikzpicture}[scale=0.82,line cap=round,line join=round,font=\small]
  \fill[blue!8] (0.2,5.3)--(1.3,5.3)--(1.7,3.6)--(2.1,5.7)--(3.1,5.7)
     --(3.418,3.0)--(2.0,3.0)--(1.6,0.5)--(0.5,0.5)--cycle;
  \fill[orange!18] (2.0,3.0)--(3.418,3.0)--(3.5,2.3)--(3.9,5.0)--(5.4,5.0)
     --(5.2,0.7)--(4.6,0.7)--(4.3,1.7)--(3.9,0.2)--(2.4,0.2)--cycle;
  \draw[gray,densely dashed] (0.306,3.6)--(3.347,3.6) (0.344,3.0)--(2.0,3.0)
     (2.1,2.3)--(5.274,2.3) (2.186,1.7)--(5.247,1.7);
  \draw[chordred,line width=1.5pt,densely dashed] (2.0,3.0)--(3.418,3.0);
  \draw[polyblue,very thick] (0.2,5.3)--(0.5,0.5) (1.3,5.3)--(1.7,3.6)--(2.1,5.7)
     (3.1,5.7)--(3.5,2.3)--(3.9,5.0) (5.4,5.0)--(5.2,0.7)
     (4.6,0.7)--(4.3,1.7)--(3.9,0.2) (2.4,0.2)--(2.0,3.0)--(1.6,0.5);
  \draw[chordred,very thick] (0.2,5.3)--(1.3,5.3) (2.1,5.7)--(3.1,5.7)
     (3.9,5.0)--(5.4,5.0) (4.6,0.7)--(5.2,0.7) (2.4,0.2)--(3.9,0.2)
     (0.5,0.5)--(1.6,0.5);
  \foreach \p in {(1.7,3.6),(3.5,2.3),(2.0,3.0),(4.3,1.7)} \fill \p circle (1.4pt);
  \node[chordred] at (2.72,3.27) {$c$};
  \node at (1.05,1.6) {$C_1$};
  \node at (4.55,3.7) {$C_2$};
\end{tikzpicture}
\caption{A cell $C$ of weight $8$ with six chords on its boundary (red,
solid). The anchored chords inside $C$ are dashed. The chord $c$ is
chord-balanced: it splits $C$ into the cells $C_1$ and $C_2$, which have four
chords on their boundaries each. The anchored chord just below $c$ is
chord-balanced as well. Each of the other six anchored chords cuts off a cell
with two chords on its boundary and leaves a cell with six, so it is not
chord-balanced.}
\label{fig:chordbalanced}
\end{figure}
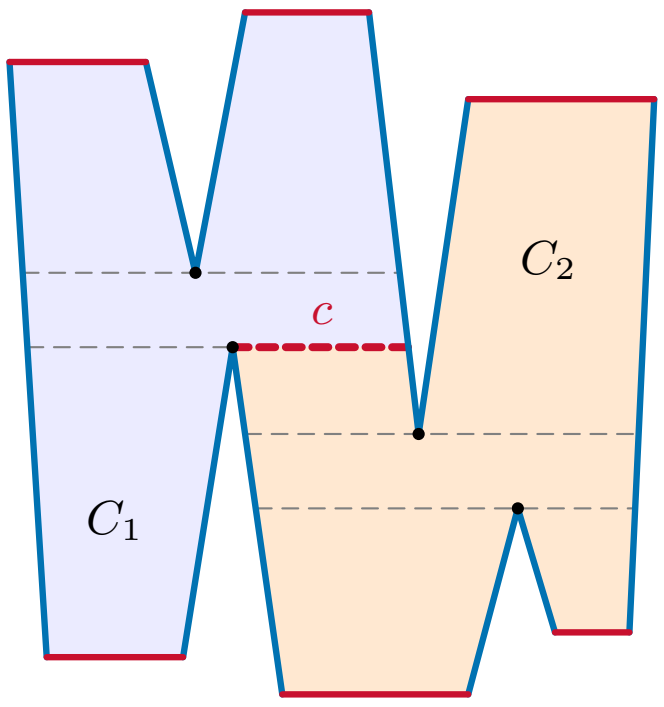

\subparagraph*{Balanced chords.}
Recall that a chord inside a cell $C$ is chord-balanced if each of the two
cells into which it splits $C$ has at most $d(C)-1$ chords on its boundary.
By Observation~\ref{obs:cells}(ii), the two cells have $d(C)+2$ chords on
their boundaries in total. So a chord is chord-balanced if and only if each
of the two cells has at least three chords on its boundary: the chord
itself, and at least two of the chords on the boundary of $C$. An example is
shown in Figure~\ref{fig:chordbalanced}.

\begin{proof}[Proof of Lemma~\ref{lem:exists}]
Let $w=w(C)$ and $d=d(C)$. Both parts are statements about the region tree
of $C$. It has $w+1$ nodes, and its maximum degree is at most four, by
Observation~\ref{obs:regions}(iii).

\emph{(a)} A tree with $N\ge 2$ nodes and maximum degree at most four has an edge whose
removal leaves at least $(N-1)/4$ nodes on each side~\cite{jordan,snir-yuster}. Indeed, if $z$ is a node whose removal leaves subtrees with at most $N/2$
nodes each, then the edge from $z$ to the largest of these subtrees has this
property.
Apply this with $N=w+1$, and let $c$ be the chord of that edge. If the two
sides have $a$ and $w+1-a$ regions, the two cells have weights $a-1$ and $w-a$.
Since both $a$ and $w+1-a$ are at least $w/4$, both weights are at most
$\tfrac34 w$.

\emph{(b)} Removing an edge of the region tree leaves two subtrees, and by
Observation~\ref{obs:regions}(ii) each of the $d$ chords on the boundary of
$C$ is on the boundary of a region of exactly one of them. As we have just
seen, the chord of this edge is chord-balanced if each of the two subtrees
receives at least two of the $d$ chords in this way. Suppose that no edge
has this property. Then for every edge, one of the two subtrees receives at
most one of the $d$ chords and the other one receives at least $d-1\ge4$; direct the
edge towards the latter. The tree has fewer edges than nodes, so some node
$z$ has no outgoing edge. Each of the subtrees attached to $z$ then receives
at most one of the $d$ chords, and the remaining ones are on the boundary of
the region $z$. So $d$ is at most the number of anchored chords inside $C$
on the boundary of the region $z$ plus the number of chords on the boundary
of $C$ that are on the boundary of the region $z$. This is at most four by
Observation~\ref{obs:regions}(iii), a contradiction.
\end{proof}

\subsection{The loop}\label{app:loop}

\begin{proof}[Proof of Observation~\ref{lem:loop}]
\emph{(i)} There are at most six initial chords. By Observation~\ref{obs:cells}(ii), each of the two cells created by
a split of a cell $C$ has at most $d(C)+1$ chords on its boundary; so a
weight split, which is applied only if $d(C)\le5$, creates cells with at
most six chords. By induction, a chord split is thus applied only if
$d(C)=6$. Such a cell
contains a chord-balanced anchored chord, by Lemma~\ref{lem:exists}(b), so
its weight is at least $1$, and the split creates two cells with at most
five chords. In particular, a cell with six chords is never created by a
chord split.

\emph{(ii)} Let $C$ and $C'$ be two cells of weight in $[s,\frac43s)$ to
which weight splits are applied, first to $C$ and later to $C'$. Then $C'$
is disjoint from $C$: otherwise it would be contained in one of the two
cells created by the split of $C$, which have weight at most
$\frac34w(C)<s$. So these cells are pairwise disjoint, and each contains at
least $s$ of the $2m+2$ anchored chords of $P$.

\emph{Termination.} A weight split is applied to a cell of weight greater
than $\tau\ge0$, in which a weight-balanced chord exists by
Lemma~\ref{lem:exists}(a). Weights are at most $2m+2$, so by~(ii) there are
finitely many weight splits, and by~(i) every chord split is applied to one
of the at most six cells of $(P,X_0(P))$ or to one of the two cells created
by a weight split.
\end{proof}

\subsection{Testing a chord}\label{app:test}

\begin{proof}[Proof of Lemma~\ref{lem:test}]
\emph{The other endpoint.} It is the first point of $P$ hit by the ray from
$x$, and it lies on a boundary polyline of $C$ or on the box. To find it, we
cover every boundary polyline of $C$ by at most two proper dyadic
subpolylines of $P$ (Observation~\ref{obs:cover}), answer the ray-shooting
query on each of them (Lemma~\ref{lem:shoot}), and keep the nearest answer.
All the points found lie on $P$, and the endpoint that we are looking for is
one of them. By Observation~\ref{obs:cells}, $C$ has at most six boundary
polylines, each with $O(w)$ edges. So there are at most twelve queries, on
polylines with $O(w)$ edges, and they take $O(w^{3/4})$ time. The
position of the endpoint on the boundary of $C$ is then found by scanning
the boundary list of $C$.

\emph{The two cells.} The two endpoints of $c$ split the cyclic boundary list
of $C$ into the boundary lists of the two new cells, which show how many
chords each of them has on its boundary. Every anchored chord
inside a cell leaves from a vertex of one of its boundary polylines, on the
side of the cell. With prefix counts of these chords along the two sides of
$\Proot$, which are computed once in $O(n)$ time, the weight of a cell is
obtained from its boundary list in $O(1)$ time.
\end{proof}

\subsection{The boundary of a sub-cell}\label{app:round}

We use the notation of Section~\ref{sec:shrink}: a round with current cell
$D$, a boundary polyline $\beta$ of $D$, one of the dyadic subpolylines $P'$
that cover it, its guide $G=R(P')$, and $I=\beta\cap P'$. We regard $I$ as a
portion of the boundary of $D$; in particular it has a side, the side of
$D$. A piece of $I$ may consist of a single point, when two chords of $G$
end at the same extremal vertex. We use two properties of pieces.
\begin{enumerate}[(P1)]
\item \emph{No chord of $G$ ends in the interior of a piece. Hence every
piece lies on the boundary of a single cell of $G$, within one of its
boundary polylines.} Indeed, suppose that a chord of $G$ ends on $I$, on the
side of $D$, strictly between the two ends of $I$. Near such a point, the
side of $D$ belongs to $D$, so the chord leaves this point into $D$, and
the point is a cut point.
\item \emph{If a chord shot from a cut point of $I$ ends on $I$, then it
ends at a cut point.} Indeed, let $e_x$ be this chord, and let $z$ be its
other endpoint. Since $z$ is a point of $P'$, and $e$ meets $P'$ only at its
endpoints, $e_x=e$ and $z$ is the other endpoint of $e$. In
Figure~\ref{fig:lemma} this happens for the chord $x_4x_5$.
\end{enumerate}

\begin{proof}[Proof of Lemma~\ref{lem:localization}]
Let $J$ and $\tilde J$ be two such pieces, with $J$ before $\tilde J$ along
$I$, and let $x_1,\dots,x_k$ be the cut points between them, in order. In
Figure~\ref{fig:lemma}, for $J=J_0$ and $\tilde J=J_3$ these are
$x_1,x_2,x_3$.

\emph{Step 1: in the guide.} We claim that one of the cut points
$x_1,\dots,x_k$, say $x$, is an endpoint of a chord $e$ of $G$ whose other
endpoint is not one of them. In the figure, $x=x_3$.

Suppose not. Then the chord at $x_1$ ends at some $x_j$ with $j>1$, like
the chord $x_1x_2$ in the figure. Exactly one cell of $G$ lies along each
side of a chord, because no chord ends on a chord. The piece just before
$x_1$, which is $J$, and the piece just after $x_j$ both lie next to the
chord $x_1x_j$, on the side away from the part of $I$ between $x_1$ and
$x_j$. So these two pieces lie on the
boundary of the same cell; in the figure, $J_0$ and $J_2$ both lie on the
boundary of $F_1$. Chords do not cross, so the chords at
$x_{j+1},\dots,x_k$ end among these points as well. Repeating the argument
from the piece just after $x_j$, we eventually reach $\tilde J$. So $J$ and
$\tilde J$ lie on the boundary of the same cell, contrary to our
assumption.

\emph{Step 2: in the current cell.} Consider the chord $e_x$ shot from $x$.
One of its endpoints is $x$, which lies between $J$ and $\tilde J$. By~(P2),
if its other endpoint lay on $I$, it would be the other endpoint of $e$,
which is not between $J$ and $\tilde J$. Hence $e_x$ is a chord inside $D$
with exactly one endpoint on the portion of the boundary of $D$ between $J$
and $\tilde J$. Since $D$ is simply connected, $J$ and $\tilde J$ lie on
different sides of $e_x$. This holds whether or not $e_x$ is blocked.
\end{proof}

\begin{proof}[Proof of Lemma~\ref{lem:round}]
Fix $\beta$, $P'$, $G$ and $I$ as above, and recall that $P'$ has fewer than
$2\ell(D)$ edges.

\emph{The bound on $\ell(D')$.} Every boundary polyline of $D'$ is a portion
of a boundary polyline of $D$. It contains no cut point in its interior,
because the chord shot from a cut point $x$ separates the part of the
boundary of $D$ just before $x$ from the part just after $x$. So it meets
$I$ within a single piece. By~(P1), this piece is part of one boundary
polyline of a cell of $G$, and therefore has $O(\ell(D)/K+1)$ edges. Since
$\beta$ is covered by two subpolylines, the bound follows.

\emph{The bound on $d(D')$.} The chords on the boundary of $D'$ are of two
kinds: chords on the boundary of $D$, of which there are at most $d(D)$, and
chords tested in this round. We show that at most ten chords of the
second kind were shot from cut points of $I$. Since there are at most
$2d(D)$ choices for $I$, the bound follows.

Let $e_x$ be a chord on the boundary of $D'$ that was shot from a cut point
$x$ of $I$. Then $D'$ lies along one side of $e_x$, and near $x$ it is
bounded by $e_x$ and by the piece of $I$ next to $x$ on that side, which we
call $J_x$. The cell of $G$ that lies along the same side of the guide chord
$e$ also has $J_x$ on its boundary. All the pieces $J_x$ that arise in this
way lie on the boundary of the same cell $F$ of $G$: otherwise, by
Lemma~\ref{lem:localization}, two of them would lie on different sides of a
chord tested in this round, whereas $D'$ lies on one side of it. So $e$ is
one of the at most five chords on the boundary of $F$, and $x$ is one of its
two endpoints.
\end{proof}

\subparagraph*{The remaining work in Algorithm~\ref{alg:search}.}
Line~\ref{line:shrink} is carried out as follows. The two endpoints of a
tested chord split the boundary of $C$ into two parts, one for each side of
the chord, and the test tells us which side is the heavy one. The boundary
polylines of the new current cell are the parts of those of the old one
that lie on the heavy side of every tested chord. With $d_t$ as in the proof
of the Splitting Lemma, finding the cut points and carrying out
line~\ref{line:shrink} in round $t$ takes $O(d_t\log d_t)$ time, after
sorting the endpoints of the tested chords along the boundary of $C$.
Splitting $C$ along the chord that is returned takes $O(1)$ time; the
boundary lists and weights of the two new cells were computed when the
chord was tested.

\section{Explicit constants}\label{app:constants}

The following values of the constants work;
they are far from optimal, and we have made no attempt to improve them.
\begin{itemize}
\item $c_0=49$. A run of $\Refine(P,m/K)$ starts with at most six chords, and
  thus at most six cells: the first chord at the highest vertex joins $P$ to
  the box and creates no new cell, and every other chord creates one. The
  proof of Lemma~\ref{lem:step1} gives at
  most $16K$ weight splits and $32K+6$ chord splits, each adding one cell:
  at most $48K+12\le49K$ cells. A small polyline has fewer than $8K$ edges,
  and its trapezoidation has at most $16K+3$ cells.
\item Separator size $24\,V^{2/3}$. Apply the planar separator
  theorem~\cite{lipton-tarjan} (at most $2\sqrt2\sqrt{N}$ nodes, leaving
  parts of at most $\frac23N$ nodes) recursively to every part with more
  than $r=V^{2/3}$ nodes. The parts of size in
  $\bigl((\frac23)^{j+1}V,(\frac23)^jV\bigr]$ are disjoint, so there are at
  most $(\frac32)^{j+1}$ of them, and they contribute at most
  $3\sqrt2\,(\frac32)^{j/2}\sqrt V$ separator nodes. Summing the geometric
  series over all $j$ with $(\frac23)^jV>r$ gives at most
  $\frac{3\sqrt2}{1-\sqrt{2/3}}\cdot\frac{V}{\sqrt r}<24\,V^{2/3}$.
\item $c_Q=3350$. A query shoots at the cells of $S$ and of one group, at
  most $25\,V^{2/3}\le25\,(49K)^{2/3}<335\,K^{2/3}$ cells, each with at most
  five boundary polylines, each covered by two dyadic subpolylines: so
  $a\le3350\,K^{2/3}$. By Observation~\ref{obs:cells}(iv) a boundary
  polyline has at most $2(m/K+1)\le\frac94\,m/K$ edges (as $m\ge8K$), so
  the dyadic subpolylines have fewer than $\frac92\,m/K$ edges, and
  $b\ge K/4.5\ge K/3350$.
\item $c_W=21$. In the proof of Lemma~\ref{lem:round}, $d(D')\le
  d(D)+10\cdot2d(D)=21\,d(D)$, and a boundary polyline of $D'$ consists of
  at most two pieces, each within a boundary polyline of a cell of a guide
  of a polyline with fewer than $2\ell(D)$ edges, so $\ell(D')\le
  2\cdot2(2\ell(D)/K+1)\le 8(\ell(D)/K+1)$.
\end{itemize}
With these values, $2^{12}c_Q^{21}<2^{258}$ and $(2c_W)^9=42^9<2^{49}$, so
$K=2^{258}$ works.

\section{Degeneracies and polygons}\label{sec:wrapup}

\subparagraph*{General position.} Vertices with equal $y$-coordinates are
handled in the usual way, by comparing vertices lexicographically by
$(y,x)$, which amounts to an infinitesimal rotation.

\subparagraph*{Rays on vertex lines.} The convention for rays that lie on
the horizontal line through a vertex $v$ is stated in
Section~\ref{sec:shooting}, and the proof of the Ray Shooting Lemma uses it.
Here we add how it is implemented. Nothing is perturbed, and no
infinitesimal quantity is ever computed.
\begin{itemize}
\item \emph{The vertex $v$.} A ray that is shot to find an initial chord
  starts at a vertex, which is $v$. Every chord is stored with the vertex on
  whose line it lies. A tested chord $e_x$ lies on the line of the guide
  chord $e$ and is shot with the vertex of $e$, and the recursive calls of
  \Shoot{} pass $v$ on unchanged. Whether $v$ is a vertex of the polyline
  at hand is decided by comparing its index with the indices of the two
  endpoints of the polyline, and whether it lies on the ray by comparing
  $x$-coordinates.
\item \emph{Small polylines.} The answer is computed directly from the
  definition, by intersecting the ray with every edge; the convention plays
  no role.
\item \emph{The cell $F$ in line~\ref{line:cell}.} The point $h$ is the
  point where the ray reaches the box, an interior point of an edge, or the
  vertex $v$, and $F$ is the cell above the points of the ray just before
  $h$. If $h$ is on the box, $F$ is the cell with the box segment that
  contains the points of the box just above $h$. If $h$ is an interior
  point of an edge, or $h=v$ and some edge goes up from $v$, let $g$ be this
  edge, or, if $v$ is a local minimum, the one of the two on the side from
  which the ray arrives; then $F$ is the cell with the boundary polyline that contains the
  part of $g$ just above $h$, on the side from which the ray arrives. If
  $h=v$ and no edge goes up from $v$, consider the chord anchored at $v$
  along which the ray arrives. If it is a chord of $R(P)$, then $F$ is the
  cell above it. Otherwise $v$ is a local maximum, because the chords at the
  endpoints of $P$ are initial chords, and the chord lies inside a cell,
  which is $F$: it is the cell with the boundary polyline that contains the
  part just below $v$ of the edge at $v$ on the side from which the ray
  arrives, seen from that side. Each case is decided by one scan over the $O(K)$ chords,
  boundary polylines and box segments of $R(P)$.
\end{itemize}

\subparagraph*{The number of edges.} We assumed that $n=2^k$. If $n$ is not
a power of two, let $2^k$ be the smallest power of two with $2^k\ge n$, so
that $2^k<2n$, and subdivide $2^k-n$ edges of the polyline by adding a new
vertex in the interior of each. The resulting polyline is still simple, has
$2^k$ edges, and covers the same set of points. Its trapezoidation contains
that of the original polyline: the only extra chords are the ones anchored
at the new vertices, and deleting them and merging the cells that they
separate takes linear time.

\subparagraph*{Polygons and triangulations.} Let $\Pi$ be a simple polygon with
$n$ vertices. Delete one edge $f$ of $\Pi$ and compute the trapezoidation
of the resulting polyline. Then walk along $f$ from one of its endpoints to
the other, from trapezoid to trapezoid. The segment $f$ crosses every chord
at most once, so the walk takes $O(n)$ time; every chord that is crossed is
cut at $f$, and the part that is no longer attached to its anchor is
discarded. The result is the trapezoidation of $\Pi$, and the trapezoids
inside $\Pi$ are identified by a traversal. Finally, the trapezoidation of
the interior of $\Pi$ is converted into a triangulation in linear time by
the algorithm of Fournier and Montuno~\cite{fournier-montuno}. In brief:
every trapezoid inside $\Pi$ has one vertex of $\Pi$ on its upper side and
one on its lower side; whenever these two vertices are not joined by an
edge of $\Pi$, the segment between them is added as a diagonal. The
diagonals split $\Pi$ into monotone polygons of a very special kind, which
are triangulated by a simple scan.

\section{Comparison with Chazelle's algorithm}\label{app:chazelle}

Our algorithm takes Chazelle's~\cite{chazelle} as its starting point. In
this appendix we describe what it keeps from his and what changes.

The overall plan is the same as in Chazelle's approach. Triangulation is reduced to the visibility
map of a polyline (his chains are our polylines), coarse maps are computed
bottom-up for a dyadic hierarchy of subpolylines, rays are shot in sublinear
time with the help of planar separators, and the coarse map of the whole
polyline is refined at the end. The two main tools are his as well: the polygon-cutting 
theorem, which for us takes the form of balanced chords, and the planar separator theorem.

The main difference is in the coarse maps. Chazelle's canonical submap of 
a chain with $m$ edges has $O(m^{1-\beta})$ regions, with $\beta=1/5$, so its
size grows with the chain. 
To construct these maps in sublinear time per chain, he merges submaps of shorter chains. This merge is the inner loop of
his algorithm, and by his own account most of the work of the paper goes
into it (\S3). It has three stages, each an algorithm with its own proof:
fusion (\S3.1), in which the chord endpoints of one submap are visited in
order while a current region of the other submap is maintained; restoring
conformality (\S3.2), in which the new chords that cut regions with too many
arcs are found by binary search through tree decompositions, with the help
of an arc-cutting oracle and a separate topological lemma about shielded
curves (Lemma~2.4), and which he calls the most delicate part of the
algorithm; and restoring granularity (\S3.3), in which chords are removed
until a maximality condition holds, this condition being what bounds the
number of regions (Lemma~2.3). The refinement at the end is a second
recursive scheme (Lemma~4.2), which recomputes and merges submaps for the
boundary of every region. Before any of this, Chazelle sets up the spherical
plane, the double boundary of a chain with its companion and duplicate
vertices, chords of length zero, empty regions, and a normal form in which
the region on the other side of an edge is found by binary search
(\S\S2--2.4). None of these notions is difficult on its own, but each of
them reappears as a case inside the merge.

\emph{We make the coarse maps small} instead. A rough trapezoidation has $O(K)$
cells whatever the length of the polyline, and a map of this size can be
built from nothing by inserting $O(K)$ chords one after the other, as long
as each chord is found in sublinear time; with $O(m^{7/8})$ per chord, the
recurrence $T(m)=2\,T(m/2)+O(m^{7/8})$ still solves to $O(m)$. The rough
trapezoidations of the shorter dyadic subpolylines are never merged and
never modified. We only read them, to answer ray-shooting queries and as
guides when testing chords. There is consequently no fusion, no
conformality or granularity to restore, no arc-cutting oracle and no tree
decomposition. The properties (R1)--(R3) of a rough trapezoidation are the
stopping condition of the \Refine{} loop, and the number of cells is
bounded by counting the splits (Lemma~\ref{lem:step1}) rather than by
a maximality condition. The final refinement is the same loop with
threshold $0$, run once on the root polyline, and its analysis is a
simple geometric sum over weight classes (Lemma~\ref{lem:step2}). A rough
trapezoidation is stored as a list of $O(K)$ cells of constant size, which
is scanned in constant time, so no search structure is needed inside it.
We work in a box and distinguish the two sides of the polyline; the chords
at the highest vertex reach the box, which makes every cell simply
connected, and simple connectivity is the only topological fact that our
proofs use.

A smaller change goes with this one. Chazelle measures a region by the
number of edges of its longest arc; we measure a cell by the number of
anchored chords missing from it. This weight is roughly additive under splits, so a
balanced chord has an obvious meaning, the polygon-cutting argument applies
to cells directly (Lemma~\ref{lem:exists}), and the cost of a split depends
only on the weight of the cell and not on the polyline it belongs to. The
same loop can therefore serve for both steps.

The difficulty left over from Chazelle's approach is the search for a balanced chord in
Section~\ref{sec:search}, which corresponds to his search for a chord that
restores conformality. It is the only search in our algorithm, and it finds
weight-balanced and chord-balanced chords similarly. Ray shooting, which Chazelle implements with
a separator structure that is preprocessed for every submap, becomes
Algorithm~\ref{alg:shoot}, a short recursion on a graph of constant size;
the idea of shooting at the separator first and then at a single component
is his (\S3.4).

Note that we have made no attempt to improve on the hidden constants in the bounds. Our constant $K$ is astronomically large,
and our ray-shooting time $O(m^{3/4})$ is worse than his
$O(\gamma^{1/3}m^{2/3})$ (Lemma~3.6).

\subparagraph*{List of differences.}
For reference, we list the differences point by point. Section and lemma
numbers in this list refer to~\cite{chazelle}.
\begin{itemize}
\item \textbf{Size of the coarse maps.} Chazelle's canonical submap of a
  chain with $m$ edges is $2^{\lceil\beta\lambda\rceil}$-granular, with
  $\beta=1/5$, and has $O(m^{1-\beta})$ regions, so it grows with the
  chain. Our rough trapezoidations have $O(K)$ cells at every level.
\item \textbf{How a coarse map is obtained.} Chazelle merges the submaps of
  shorter chains, in three stages: fusion, conformality, granularity
  (\S3.1--3.3). We build every rough trapezoidation from scratch, by
  inserting $O(K)$ balanced chords, and only consult the rough
  trapezoidations of shorter polylines.
\item \textbf{The invariant.} Chazelle's submaps are \emph{conformal}
  (every region has at most four exit chords) and \emph{$\gamma$-granular}
  (every arc has at most $\gamma$ edges, and the maximality condition
  described above holds), and both properties have to be restored after
  every merge. Our properties (R1)--(R3) are simply the stopping condition
  of the loop. We have no maximality condition, and (R3) plays the role of
  conformality, with five chords in place of four.
\item \textbf{The measure of a region.} Chazelle's weight of a region is
  the largest number of edges in one of its arcs, whereas our weight of a
  cell is the number of anchored chords that are missing from it.
\item \textbf{The role of polygon cutting.} In Chazelle's algorithm the
  centroid decomposition of the tree of a submap is an auxiliary search
  structure, which is computed and stored with every submap (\S2.3). For
  us, splitting along a balanced chord is the main loop itself, and no
  decomposition is stored.
\item \textbf{Regions with too many chords.} Chazelle's fusion creates
  regions with more than four arcs, though boundedly many, and bringing
  them back to four is the delicate part of the merge. In our loop a weight
  split may create a cell with six chords; such a cell is split once more
  along a chord-balanced chord, which is found by the same search as a
  weight-balanced one.
\item \textbf{Finding a new chord.} Chazelle finds new chords in two
  different ways: during fusion, by shooting from the chord endpoints of
  one submap at the other (Lemma~3.1), and during the restoration of
  conformality, by binary search through tree decompositions (Lemma~3.2).
  We have a single procedure, which tests the chords suggested by the
  guides and keeps the sub-cell on the heavy side of all of them.
\item \textbf{Refinement.} Chazelle's down-phase is a separate recursive
  scheme (Lemma~4.2), which recomputes and merges submaps of the boundary
  of every region and proceeds by induction on the granularity. Our
  refinement is the \Refine{} loop again, with threshold $0$.
\item \textbf{Ray shooting.} The idea is the same in both algorithms: shoot
  at the separator first, and then at one of the parts that it separates.
  Chazelle cuts the dual graph of a submap, which has
  $\mu=O(m/\gamma+1)$ nodes, by repeated application of the separator
  theorem into parts of $O(\mu^{2/3})$ nodes with $O(\mu^{2/3})$ separator
  nodes, and a query examines the separator regions and the regions of one
  part naively, in $O(\gamma^{1/3}m^{2/3})$ time (Lemma~3.6). We turn this
  into a recursion $Q(m)\le a\,Q(m/b)+O(1)$ with $a\le\frac12b^{3/4}$,
  which gives $O(m^{3/4})$.
\item \textbf{Computing separators.} Chazelle runs the linear-time
  algorithm of Lipton and Tarjan repeatedly (\S3.4). Our graphs have
  constant size, so any separator algorithm will do, and its running time
  does not matter.
\item \textbf{Decomposing a piece of the polyline.} Chazelle needs an
  arc-cutting oracle, which cuts a subarc into $O(\lambda)$ chains, at most
  two per grade, whose submaps are available (\S3, \S4.1). We cover a piece
  with $t$ edges by two dyadic subpolylines with fewer than $2t$ edges
  (Observation~\ref{obs:cover}).
\item \textbf{Ambient space and conventions.} Chazelle works in the
  spherical plane, with the double boundary, companion and duplicate
  vertices, chords of length zero, empty regions, and arcs that double back
  (\S2--2.2). We work in a bounding box, distinguish the two sides of the
  polyline, and start from at most six initial chords.
\item \textbf{Representation.} Chazelle's normal form consists of
  arc-structures that point into the input table, an arc-sequence table in
  the order of the double boundary, the tree of the submap and its tree
  decomposition, and it relies on double identification by binary search
  (\S2.4). A rough trapezoidation is a list of $O(K)$ cells, each with a
  boundary list of constant length.
\item \textbf{Analysis.} Chazelle's analysis is parametrized by $\beta$,
  $\lambda$ and $\gamma$: the cost of a grade decreases geometrically in
  $\lambda$ for $\beta=1/5$ (\S4.1), and the refinement is analysed by an
  induction with the bound $(c-1/\lambda)2^{\ell}$ (\S4.2). Ours consists of
  the recurrence $T(m)=2\,T(m/2)+O(m^{7/8})$ for Step~1 and a geometric sum
  over weight classes for Step~2.
\end{itemize}

\end{document}